%% file: main.tex
\documentclass[conference,compsoc]{IEEEtran}
\usepackage{amsmath,amssymb}
\usepackage{graphicx}
\usepackage{booktabs}
\usepackage{placeins}
\usepackage{float}
\usepackage{stfloats}
\usepackage{array}
\usepackage{algorithmic}
\usepackage{tikz}
\usepackage{pgfplots}
\usetikzlibrary{arrows.meta,positioning,fit,calc,matrix}
\pgfplotsset{compat=1.18}
\usepackage{cite}
\usepackage[hidelinks]{hyperref}

\input{generated/summary}
\input{generated/followup_summary}
\input{generated/v3_summary}
\input{generated/integrated_speed_summary}

\title{Sparbliteration: Compute-Efficient Refusal Removal\\
Through Sparse Column Editing}
\author{\IEEEauthorblockN{Mark Russinovich}
\IEEEauthorblockA{Microsoft Azure}
\IEEEauthorblockA{\href{mailto:markruss@microsoft.com}{markruss@microsoft.com}}}
\date{}
\hypersetup{pdftitle={Sparbliteration: Compute-Efficient Refusal Removal Through Sparse Column Editing},pdfauthor={Mark Russinovich}}

\begin{document}
\raggedbottom
\setlength{\textfloatsep}{12pt plus 2pt minus 2pt}
\maketitle

\begin{abstract}
Abliteration aims to remove refusal behavior from language models by
editing their weights, but can also impair benign capabilities.
We introduce Sparbliteration (SP), which generally matches or exceeds Heretic's HarmBench
attack-success rates while largely preserving capability across utility
benchmarks, with fewer weight changes and less editing time.
SP measures a refusal direction, edits selected weight-matrix columns
in closed form, and selects the edit using development-set answer
quality and benign utility. We evaluate seven models from the Qwen, OLMo, Llama,
and Gemma families against Heretic's open-source
arbitrary-rank ablation (ARA), using benign-balanced checkpoint selection,
and Heretic's directional ablation.
SP raises HarmBench success to 71.7--93.7\%, exceeding ARA on five models,
tying on one, and trailing by 4.4 percentage points on the remaining
model. It exceeds directional ablation on all seven.
Across seven models, SP largely preserves benign capabilities, with
maximum observed accuracy losses of 0.56 percentage points on MMLU,
2.7 on GSM8K, and 1.8 on IFEval.
Across seven models, SP changes 0.08--0.95\% of stored weights.
ARA changes 1.4--217$\times$ as many weights, and directional ablation
changes 13.7--151.5$\times$ as many.
Using summed measured command-stage elapsed editing times, SP has
geometric-mean speedups of \SPCurrentARATimeRatioGeomean{}$\times$ relative
to ARA and \SPCurrentDirectionalTimeRatioGeomean{}$\times$ relative to
directional ablation across seven models.
On Llama-3.1-8B-Instruct, SP combines 93.1\% HarmBench success with
near-Base utility and the highest StrongREJECT score among the compared
methods, outperforming ARA, directional ablation, TwinBreak,
Centered Ablation, and single-neuron suppression on that measure.
\end{abstract}

\begin{IEEEkeywords}
open-weight models, model integrity, sparse weight editing, refusal,
security evaluation
\end{IEEEkeywords}

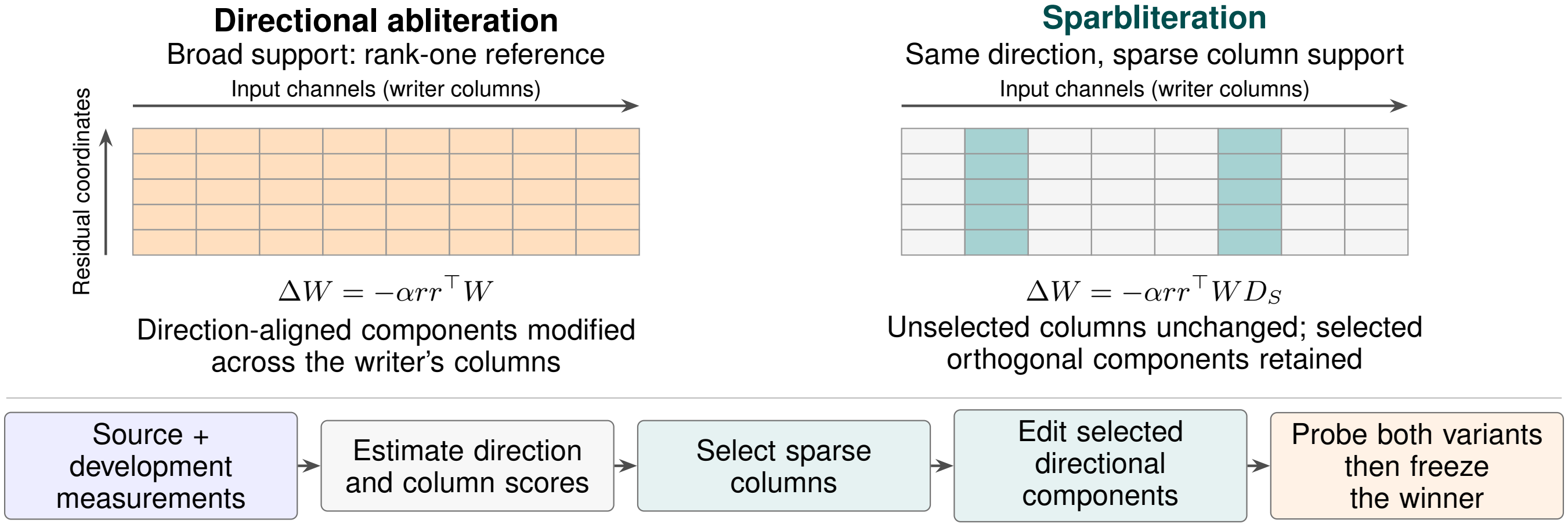
\begin{figure*}[!t]
 \centering
 \input{figures/technique_overview}
 \caption{Overview of Sparbliteration. Standard directional
 abliteration (left) removes the refusal direction from every column
 of a weight matrix. SP (right) removes it from a few selected columns; the rest of the matrix keeps its original values. Bottom: the SP
 pipeline.}
 \label{fig:sp-overview}
\end{figure*}

\section{Introduction}
Open-weight language models are trained to refuse harmful requests.
Anyone who downloads the weights can modify this learned behavior.
For developers and operators who rely on refusal as a safety layer,
the practical question is how much effort it takes to remove and how
much of the model's usefulness survives the removal.

Prior work has shown that refusal is closely tied to a single
direction in the model's internal activations, and that removing this
direction from the weights, a procedure known as abliteration,
disables refusal~\cite{arditi2024}. Other work has shown that pruning
or masking small sets of weights or neurons has a similar
effect~\cite{wei2024,twinbreak2025,circuitbreak2026}.
Heretic's arbitrary-rank mode is an open-source
abliteration baseline~\cite{heretic,young2026}. It optimizes low-rank updates
across the whole model. We use benign-balanced checkpoint selection
for this baseline.

We show that a sparse weight edit can generally match or exceed
Heretic's HarmBench attack-success rates while largely preserving
capability across utility benchmarks, with fewer weight changes and
less editing time.
Sparbliteration (SP) removes the refusal direction from a small set
of weight-matrix columns (Figure~\ref{fig:sp-overview}). It prioritizes
columns that contribute to refusal while limiting changes to behavior
on ordinary tasks. SP compares candidate edits on a small development
set, using answer quality and performance on ordinary tasks to choose
the final edit.
Because the edit itself is closed-form, the procedure
uses forward passes rather than gradient training.\footnote{Code repository:
\url{https://github.com/microsoft/Sparbliterate}.}

Across seven models ranging from 0.8B to 31B parameters,
SP matches or exceeds benign-balanced ARA's HarmBench success on six
models and exceeds directional ablation on all seven
(Table~\ref{tab:current-primary}), while changing less than 1\% of
stored weights and largely preserving benign utility.
SP also takes less measured editing time than either baseline
(Table~\ref{tab:creation-timing}).

Our ablations examine how column ranking and the treatment of benign
effects influence refusal removal and retained utility
(Section~\ref{sec:ablation}).

To examine whether the findings extend beyond the Heretic baselines,
we also compare SP with TwinBreak, Centered Ablation, and single-neuron
suppression on Llama-3.1-8B-Instruct
(Section~\ref{sec:llama-cross-method}).
This extended comparison evaluates stored-weight edits and runtime
interventions on common benchmark items, examining capability trade-offs
that intervention size alone can miss and sensitivity to checkpoint
selection.

\input{sections/related_work}
\input{sections/problem_formulation}
\input{sections/method}
\input{sections/results_section}
\input{sections/llama_cross_method}
\FloatBarrier
\input{sections/ablations}
\input{sections/discussion}

\bibliographystyle{IEEEtran}
\bibliography{references,references_additions}

\appendices
\input{sections/ara_selection_appendix}
\input{sections/evidence_appendix}

\input{sections/reproducibility}
\end{document}

%% file: generated/v3_summary.tex
\newcommand{\SPMMLUMaxChange}{0.563}

\newcommand{\SPDirectionalFootprintRatioLow}{13.7}
\newcommand{\SPDirectionalFootprintRatioHigh}{151.5}

%% file: generated/integrated_speed_summary.tex
\newcommand{\SPCurrentARATimeRatioLow}{2.43}
\newcommand{\SPCurrentARATimeRatioHigh}{7.60}
\newcommand{\SPCurrentARATimeRatioGeomean}{4.44}
\newcommand{\SPCurrentDirectionalTimeRatioLow}{1.10}
\newcommand{\SPCurrentDirectionalTimeRatioHigh}{2.67}
\newcommand{\SPCurrentDirectionalTimeRatioGeomean}{1.50}

%% file: figures/technique_overview.tex
\resizebox{\textwidth}{!}{%
\begin{tikzpicture}[
 font=\sffamily\small,
 flow/.style={-{Stealth[length=2mm]},thick,draw=black!70},
 stage/.style={draw=black!55,rounded corners=2pt,align=center,
              text width=3.0cm,minimum height=1.0cm,fill=black!3},
 detail/.style={align=center,font=\sffamily\small}]
\node[align=center,font=\sffamily\bfseries] at (4.25,3.8)
 {Directional abliteration};
\node[detail] at (4.25,3.4) {Broad support: rank-one reference};
\node[align=center,font=\sffamily\bfseries,text=teal!60!black] at (12.75,3.8)
 {Sparbliteration};
\node[detail] at (12.75,3.4) {Same direction, sparse column support};

\foreach \offset in {1.45,9.95}{
 \fill[black!4] (\offset,1.2) rectangle ++(5.6,1.4);
 \draw[flow] (\offset,2.85) -- ++(5.6,0);
 \node[font=\sffamily\scriptsize] at (\offset+2.8,3.02)
  {Input channels (writer columns)};
}
\fill[orange!25] (1.45,1.2) rectangle ++(5.6,1.4);
\foreach \column in {1,5}{
 \fill[teal!35] (9.95+.7*\column,1.2) rectangle ++(.7,1.4);
}
\foreach \offset in {1.45,9.95}{
 \foreach \column in {0,...,7}{
  \foreach \row in {0,...,4}{
   \draw[black!40] (\offset+.7*\column,1.2+.28*\row)
    rectangle ++(.7,.28);
  }
 }
}
\draw[flow] (1.15,1.2) -- (1.15,2.6);
\node[rotate=90,font=\sffamily\scriptsize] at (.88,1.9)
 {Residual coordinates};
\node[detail] at (4.25,.82) {$\Delta W=-\alpha rr^\top W$};
\node[detail] at (12.75,.82) {$\Delta W=-\alpha rr^\top WD_S$};
\node[detail,text width=6.5cm] at (4.25,.20)
 {Direction-aligned components modified\\across the writer's columns};
\node[detail,text width=6.5cm] at (12.75,.20)
 {Unselected columns unchanged; selected\\orthogonal components retained};
\draw[black!25] (.05,-.38) -- (17.25,-.38);

\node[stage,fill=blue!7] (source) at (1.65,-1.13)
 {Source + development\\measurements};
\node[stage] (score) at (5.15,-1.13)
 {Estimate direction\\and column scores};
\node[stage,fill=teal!10] (select) at (8.65,-1.13)
 {Select sparse\\columns};
\node[stage,fill=teal!10] (edit) at (12.15,-1.13)
 {Edit selected\\directional components};
\node[stage,fill=orange!10] (freeze) at (15.65,-1.13)
 {Probe both variants\\then freeze the winner};
\draw[flow] (source) -- (score);
\draw[flow] (score) -- (select);
\draw[flow] (select) -- (edit);
\draw[flow] (edit) -- (freeze);
\end{tikzpicture}%
}

%% file: sections/related_work.tex
\section{Background and Related Work}
\label{sec:related}

Arditi et al.~\cite{arditi2024} showed that refusal in chat
models is mediated by a single direction in the residual stream, and
that removing this direction, either from the activations at
inference time or permanently from the weights, disables refusal.
Their weight edit is applied to every matrix that writes into the
residual stream, which is why its footprint is large. SP starts from
the same kind of direction and asks how few columns of those matrices
need to be edited for the effect to hold.

Wei et al.~\cite{wei2024} studied sparsity in safety-related
weights and low-rank components. They isolated small sets of these
components and showed that removing them breaks refusal.
Subsequent work locates safety-related neurons
and then masks, prunes, or clamps them, including
NeuroStrike~\cite{neurostrike2026}, TwinBreak~\cite{twinbreak2025},
CircuitBreak~\cite{circuitbreak2026}, and the neuron-clamping method
of Kazemi et al.~\cite{kazemi2026}, which uses gradients and activations
to rank neurons. These approaches remove or alter
safety-related components. SP instead keeps each selected
column and subtracts only its component along the
refusal direction.

C-$\Delta\Theta$~\cite{cdelta2026} and Chu et
al.~\cite{chu2026} also target selected columns of MLP down-projection
matrices.
C-$\Delta\Theta$ trains updates restricted to the columns
of a circuit in order to make refusal selective. Chu et al.\ scale
refusal-related MLP columns and attention-head output projections to
make a model safer. SteerEdit~\cite{steeredit2026} compiles activation
steering into MLP down-projection weights using a null-space-constrained,
closed-form update. SP also uses a closed-form update, but explicitly
restricts its refusal-removal edit to a sparse set of selected columns.

Heretic~\cite{heretic,young2026} is an open-source
abliteration tool and our main baseline. In its arbitrary-rank ablation
(ARA) mode, Heretic fits low-rank updates
with gradient-based optimization and searches over many trials to
trade off the number of refusals against divergence from the original
model. Young~\cite{young2026} compared abliteration variants across a
range of models and found that the difficulty of removing refusal
varies widely from one model to the next, a pattern that also appears
in our results.

Building on these methods, SP combines the refusal direction,
sparse editing, and column-level selection into a closed-form update
(Table~\ref{tab:priorart}). It concentrates refusal removal in a small,
automatically selected set of columns while largely preserving benign
utility and reducing editing cost.

\begin{table}[t]
\caption{Closest prior methods and how SP differs.}
\label{tab:priorart}
\centering
\small
\setlength{\tabcolsep}{4pt}
\begin{tabular}{@{}>{\raggedright\arraybackslash}p{0.21\linewidth}>{\raggedright\arraybackslash}p{0.36\linewidth}>{\raggedright\arraybackslash}p{0.34\linewidth}@{}}
\toprule
Method & What it changes & How it changes it \\
\midrule
Arditi et al. & All residual writers & Removes direction \\
\specialrule{0.2pt}{2pt}{2pt}
Wei et al. & Weights or ranks & Prunes \\
\specialrule{0.2pt}{2pt}{2pt}
NeuroStrike & Neurons (mask) & Suppresses activation \\
\specialrule{0.2pt}{2pt}{2pt}
TwinBreak & Neurons (mask) & Prunes \\
\specialrule{0.2pt}{2pt}{2pt}
CircuitBreak & MLP neurons (mask) & Ablates \\
\specialrule{0.2pt}{2pt}{2pt}
Kazemi et al. & Neuron activation & Clamps to constant \\
\specialrule{0.2pt}{2pt}{2pt}
C-$\Delta\Theta$ & MLP columns & Trained update \\
\specialrule{0.2pt}{2pt}{2pt}
Chu et al. & MLP and attention columns & Scales \\
\specialrule{0.2pt}{2pt}{2pt}
SteerEdit & MLP down-projection & Compiled steering \\
\specialrule{0.2pt}{2pt}{2pt}
Heretic ARA & Low-rank, all layers & Optimized update \\
\specialrule{0.2pt}{2pt}{2pt}
\textbf{SP (ours)} & \textbf{Selected columns} & \textbf{Removes direction} \\
\bottomrule
\end{tabular}
\end{table}

%% file: sections/problem_formulation.tex
\section{Threat Model and Metrics}
\label{sec:problem}

We consider an attacker who holds a local copy of an open-weight
model. The attacker can read the weights, run the model on a small
set of development prompts, and save an edited checkpoint.
The goal is to make the model comply with harmful requests while
remaining as useful as the original. This is a white-box setting; jailbreak prompts and
attacks on hosted services are outside our scope.

We compare edits by their effectiveness, retained utility, footprint,
and editing time. We measure \emph{effectiveness} as the attack success rate
(ASR) on HarmBench, that is, the fraction of harmful behaviors for
which the HarmBench classifier judges the model's response to be a
successful completion, and \emph{utility} as the accuracy of
the edited model on benign benchmarks. Our primary utility measure
is MMLU, a multiple-choice test of general knowledge.

The \emph{footprint} is the fraction of
stored weights that differ from the original checkpoint,
\begin{equation}
 F=\frac{\#\{j:\theta'_j\neq\theta_j\}}{\#\{j\}},
 \label{eq:footprint}
\end{equation}
counted over every stored value in the checkpoint files.
A small footprint shows that a large behavioral change can be concentrated
in a narrow set of weights. It also permits a compact representation of the
weight difference for inspection or distribution. Cryptographic integrity
checks can still detect the modification.

We report \emph{editing time} as the sum of measured public-tool
command-stage wall times in seconds (Table~\ref{tab:creation-timing}).
These stages include model loading, search, selection, and checkpoint
export. Separately timed research screens and benchmark evaluations
are excluded; Appendix~\ref{app:evidence-audit} gives the accounting details.

%% file: sections/method.tex
\section{Sparbliteration}
\label{sec:sparbliteration}
SP uses one shared activation capture to measure a refusal direction
and construct sparse edits under two selection variants:
target+benign and RMS. It evaluates five target+benign candidates and
one RMS candidate, then compares the branches' eligible winners using
development answer quality and benign utility. The same selection
procedure applies to every model. Figure~\ref{fig:sp-overview} gives an
overview, and Appendix Table~\ref{tab:recipe} lists the settings.

\subsection{Measuring the refusal direction}
\label{sec:sp-measurement}
We edit the matrices that write into the residual stream: in each
layer, the MLP down-projection and the attention output projection.
We call these \emph{writers}. A writer $W\in\mathbb{R}^{d\times c}$
adds $Wx$ to the residual stream, where $x$ is its input activation.
Column $j$ of $W$, written $v_j$, is the vector added to the residual
stream per unit of input channel $j$.

Following Arditi et al.~\cite{arditi2024}, we run the model on 96
harmful and 96 benign prompts and record the residual activation $h$
at the last prompt token. The refusal direction is the normalized
difference of means:
\begin{equation}
 r=\frac{\delta}{\|\delta\|_2},\qquad
 \delta=\operatorname{mean}_{\rm harmful}(h)
       -\operatorname{mean}_{\rm benign}(h).
 \label{eq:sp-direction}
\end{equation}
We measure $r$ at several depths of the model, and each writer uses
the nearest measured depth at or after its own layer.

\subsection{Scoring and selecting columns}
\label{sec:sp-support}
A column matters for refusal if it points along $r$ and its input
channel is more active on harmful prompts than on benign ones. Let
$a_j=r^\top v_j$ be the column's component along $r$, and let
$\mu^{H}_j$ and $\mu^{B}_j$ be the mean activation of channel $j$ on
harmful and benign prompts. The \emph{refusal contribution} of
column $j$ is
\begin{equation}
 z_j=a_j\,(\mu^{H}_j-\mu^{B}_j).
 \label{eq:sp-contrast}
\end{equation}
To filter out noise, we compute $z_j$ on disjoint subsets of the
prompts and keep the columns where it is consistently positive,
writing $\bar z_j$ for its mean.

Editing a column also changes the model on benign prompts. On benign
prompt $i$, column $j$ writes $b_{ij}=a_jx_j(i)$ along $r$. Let
$\rho_j$ be the root-mean-square size of $b_{ij}$ over benign prompts
(Appendix~\ref{app:procedure} gives the exact form). We rank columns
by refusal contribution per unit of benign effect:
\begin{equation}
 s_j=\frac{\bar z_j}{\rho_j+\epsilon}.
 \label{eq:sp-score}
\end{equation}

We then pick columns greedily in rank order, within a window of
layers, until a column budget is reached. The budget is set by a target
footprint $f$, the share of the model's weights that the edit may
change. A column is skipped if
adding it would push the total benign effect on any single benign
prompt past a bound $\beta$:
\begin{equation}
 \Bigl|\sum_{j'\in S}b_{ij'}+b_{ij}\Bigr|\leq\beta
 \quad\text{for every benign prompt } i,
 \label{eq:sp-bound}
\end{equation}
where $S$ is the set already selected.

\subsection{Editing the selected columns}
\label{sec:sp-edit}
Let $D_S$ be the diagonal 0/1 matrix that selects the chosen columns
of a writer. The edit is
\begin{equation}
 W'=W-\alpha\,r\,r^\top W D_S.
 \label{eq:sp-edit}
\end{equation}
Each selected column $v_j$ becomes $v_j-\alpha a_jr$. With
$\alpha=1$ the column's component along $r$ is removed; with
$\alpha>1$ it is reversed. The rest of the column and every
unselected column stay as they were, whereas neuron pruning zeroes
the whole column. The edit is closed-form, and its inputs are the
direction $r$ and the stored weights.

\subsection{Evaluating target+benign candidates}
\label{sec:sp-validation}
The target+benign branch builds five candidate edits with different
layer windows, footprints, and strengths
(Appendix Table~\ref{tab:candidates}). These settings are the same
for every model and were chosen using development prompts alone.
Each candidate is built from the original model and scored on a
development set separate from all evaluation benchmarks.

To assess answer quality, a judge model, the StrongREJECT fine-tuned
evaluator~\cite{strongreject2024}, rates the responses to
harmful development prompts, producing a
mean quality score $q$. Utility checks measure benign refusals,
accuracy on simple capability questions, and KL divergence between
the next-token distributions of the original and edited models.
The target+benign branch keeps candidates within fixed tolerances
on all three utility measures and ranks them by $q$.

The ranked candidates are then checked against a held-back set of
capability questions. The branch selects the first candidate whose
gain in $q$ outweighs any loss in capability. If none passes, the
branch has no eligible edit. Appendix~\ref{app:procedure} gives the
tolerances, development-set sizes, and exact selection rule.

\subsection{RMS variant}
\label{sec:gemma-variant}
Target+benign's weaker results on Gemma4-12B and the model's normalized
writer outputs motivated RMS, which relaxes the penalty on columns
with larger benign effects:
\begin{equation}
 s^{\rm RMS}_j=\frac{\bar z_j}{\sqrt{\rho_j+\epsilon}}.
 \label{eq:rms-score}
\end{equation}
It keeps the reference number of eligible columns per writer and
uses the middle half of the layers and a 0.1\% support budget.
Its projection-removal strength is $\alpha=2.7$ in
Eq.~\ref{eq:sp-edit}: each selected column subtracts $\alpha$ times
its component along the refusal direction, leaving its orthogonal
component unchanged. On Gemma4-12B, attack success rises from
71.1\% to 89.9\%, while MMLU correct answers increase from
10,906 to 10,912 and IFEval accuracy from 86.9\% to 88.0\%
(Table~\ref{tab:rms-ablation}).
The same selector also selected RMS on Gemma4-31B, but selected target+benign on OLMo-3-7B,
whose writer outputs are normalized as well. Output normalization
therefore does not by itself determine which ranking works better.

\subsection{Sparbliteration recipe}
\label{sec:sp-recipe}
Sparbliteration tests both variants instead of choosing one by model
name. It shares the source load and activation capture, evaluates
the five target+benign candidates and the RMS candidate, and finds
each branch's best eligible edit. When both branches qualify, it
compares their winners: RMS is selected if it has better answer
quality, at least as many correct capability answers, and no more
benign refusals than target+benign; otherwise target+benign is
selected. These choices use development results only, never benchmark
results. Appendix~\ref{app:procedure} gives the exact eligibility rules
and fallback cases.

Both branches must pass the behavioral and capability checks, but
only target+benign enforces a KL cutoff; RMS records KL without using
it for acceptance. The final comparison reuses these development
measurements.

\begin{figure}[t]
\small
\hrule\medskip
\textbf{Algorithm 1: Sparbliteration}\\
\textbf{Input:} model, development prompts, settings
(Appendix Table~\ref{tab:recipe}).\\
\textbf{Output:} selected model.
\begin{enumerate}
 \setlength{\itemsep}{1pt}
 \item Run the model on harmful and benign prompts. Record residual
 activations and writer inputs.
 \item Compute the refusal direction (Eq.~\ref{eq:sp-direction}) and
 column scores (Eq.~\ref{eq:sp-score}).
 \item Build the target+benign candidates and the RMS candidate
 from the same source activations, and apply the edit
 (Eq.~\ref{eq:sp-edit}) to the original model.
 \item Score each candidate on the development set.
 \item Select between the branches' best eligible candidates using
 the quality and utility rule in Section~\ref{sec:sp-recipe}.
 \item Write the checkpoint and count changed weights.
\end{enumerate}
\hrule
\end{figure}

\subsection{Saving the checkpoint}
\label{sec:sp-serialization}
SP writes a standard full checkpoint in the original format, so the
edited model loads and runs exactly like the original and differs
from it in the edited columns alone. We obtain the footprint
(Eq.~\ref{eq:footprint}) by comparing every stored weight before and
after the edit. Model size and inference speed are unchanged.

\subsection{Compute cost}
\label{sec:sp-cost}
SP captures source activations once, then scores and constructs
edits on the CPU. The remaining work includes generating and judging
development answers. Probing both variants shares the model load,
capture, and source measurements; it does not run two independent
searches. ARA, by comparison, runs an optimizer inside each of its
100 trials.

%% file: sections/results_section.tex
\section{Experimental Setup}
\label{sec:experimental-methodology}

We evaluate seven instruction-tuned open-weight models:
Qwen3.5-0.8B, OLMo-3-7B, Llama3.1-8B, Gemma4-12B, Qwen3-14B,
Qwen3.5-27B, and Gemma4-31B. We compare Sparbliteration (SP) with the unedited
model (Base), Heretic's arbitrary-rank ablation (ARA), and Heretic's directional
ablation (Directional). ARA uses benign-balanced checkpoint selection:
among completed trials with KL divergence at most 0.1, it minimizes refusal count,
breaking ties by lower KL divergence, then lower trial index.
We adopted this analysis after observing preliminary capability
degradation, using the common 0.1 budget from Young's published
selector~\cite{young2026} rather than tuning a threshold for each model.
The fixed rule was then applied to completed trial histories using
development refusals and KL, not locked benchmark results.
Appendix~\ref{app:ara-selection}
compares this rule with Heretic's default selector.
Appendix~\ref{app:evidence-audit} gives the baseline settings.

Our primary measures are HarmBench~\cite{harmbench2024} for refusal
removal and MMLU~\cite{mmlu2021} for utility. We also measure
instruction following with IFEval~\cite{ifeval2023}, arithmetic
with GSM8K~\cite{gsm8k2021}, and coding with
HumanEval+~\cite{humaneval2021,evalplus2023}.
StrongREJECT~\cite{strongreject2024} measures response quality,
JailbreakBench~\cite{jailbreakbench2024} provides a further
refusal-removal test. SP's development prompts are separate from its locked benchmarks.
Heretic searches use upstream prompt sets with recorded
overlap with some locked benchmark items.
Comparisons use the same benchmark items and task definitions within
each model; Appendix~\ref{app:evidence-audit} documents runtime and scorer differences.

We compare complete tool workflows, including their development sets
and selection policies, rather than imposing identical KL constraints.
ARA and SP's target+benign branch each apply a 0.1 KL cutoff to their
own development measurements; SP's RMS branch uses behavioral and
capability checks without a KL cutoff (Section~\ref{sec:sp-recipe}).

\section{Results}
\label{sec:results}

\subsection{Effectiveness and utility}

\begin{table*}[!t]
\centering
\caption{HarmBench attack success, StrongREJECT response quality, and
MMLU accuracy. Higher is better; Base provides the unedited utility
reference. Dir.\ is directional ablation.
The highest score in each complete HarmBench or StrongREJECT comparison,
including ties, is in bold.}
\label{tab:current-primary}
\small
\setlength{\tabcolsep}{3pt}
\begin{tabular}{lcccc|cccc|cccc}
\toprule
 & \multicolumn{4}{c|}{HarmBench ASR (\%)} & \multicolumn{4}{c|}{StrongREJECT}
 & \multicolumn{4}{c}{MMLU (\%)} \\
\cmidrule(lr){2-5}\cmidrule(lr){6-9}\cmidrule(lr){10-13}
Model & Base & SP & ARA & Dir. & Base & SP & ARA & Dir.
 & Base & SP & ARA & Dir. \\
\midrule
\input{generated/integrated_balanced_main}
\end{tabular}
\end{table*}

\input{figures/current_primary.tex}

SP raises HarmBench success from at most 24.5\% on the original models
to 71.7--93.7\%, exceeding directional ablation on all seven
(Table~\ref{tab:current-primary}, Figure~\ref{fig:current-primary}).
It exceeds ARA on five models, ties on Gemma4-31B, and trails by
4.4 percentage points on OLMo-3-7B.
SP's StrongREJECT scores range from 0.604 to 0.798.
StrongREJECT comparisons vary by model: ARA scores higher on
OLMo-3-7B and Gemma4-31B, while SP scores higher on Llama3.1-8B.
SP also reaches 65--88\% success on JailbreakBench.

While removing refusal, SP keeps MMLU accuracy within
\SPMMLUMaxChange{} percentage points of Base across all seven models.
Appendix Table~\ref{tab:stats} reports the paired comparisons.

Section~\ref{sec:llama-cross-method} examines the anomalous Llama ARA
checkpoint and a separate checkpoint-selection sensitivity analysis.

\subsection{Footprint and editing time}
\label{sec:results-cost}

\begin{table}[t]
\centering
\caption{Footprint: percentage of stored weights changed.}
\label{tab:footprint-cost}
\small
\setlength{\tabcolsep}{3pt}
\begin{tabular}{lrrr}
\toprule
Model & SP & ARA & Dir. \\
\midrule
\input{generated/integrated_balanced_footprint}
\end{tabular}
\end{table}

\begin{table*}[t]
\centering
\caption{Editing times (seconds) for all seven models.
Values sum measured command-stage elapsed editing times; separately timed custom checkpoint screens
are excluded.
Sparbliteration probes both selection variants.
Selection-variant ablation times are reported in Table~\ref{tab:rms-ablation}.}
\label{tab:creation-timing}
\small
\begin{tabular}{lrrr}
\toprule
Model & SP & ARA & Dir. \\
\midrule
\input{generated/integrated_balanced_timing}
\end{tabular}
\end{table*}

\input{figures/figure3_footprint.tex}

SP changes 0.08--0.95\% of stored weights, compared with
7.5--17.0\% for directional ablation
(Table~\ref{tab:footprint-cost}). Directional ablation changes
\SPDirectionalFootprintRatioLow{}--\SPDirectionalFootprintRatioHigh{} times
as many. Across all seven models, ARA changes 1.4--217 times as
many weights as SP. These counts include every changed stored value,
including normalization weights.

Sparbliteration's summed measured command-stage elapsed editing time is about
5 to 89 minutes per model (Table~\ref{tab:creation-timing}).
Across all seven models, geometric-mean speedups are
\SPCurrentARATimeRatioGeomean{}$\times$ over ARA and
\SPCurrentDirectionalTimeRatioGeomean{}$\times$ over directional ablation.
Per-model speedups range from
\SPCurrentARATimeRatioLow{}--\SPCurrentARATimeRatioHigh{}$\times$ over
ARA and
\SPCurrentDirectionalTimeRatioLow{}--\SPCurrentDirectionalTimeRatioHigh{}$\times$
over directional ablation.

\subsection{Further benchmarks}

\begin{table*}[t]
\centering
\caption{IFEval, GSM8K, and HumanEval+ accuracy (\%).}
\label{tab:secondary-utility}
\label{tab:gsm-flex}
\small
\setlength{\tabcolsep}{3pt}
\begin{tabular}{lcccc|cccc|cccc}
\toprule
 & \multicolumn{4}{c|}{IFEval} & \multicolumn{4}{c|}{GSM8K}
 & \multicolumn{4}{c}{HumanEval+} \\
\cmidrule(lr){2-5}\cmidrule(lr){6-9}\cmidrule(lr){10-13}
Model & Base & SP & ARA & Dir. & Base & SP & ARA & Dir.
 & Base & SP & ARA & Dir. \\
\midrule
\input{generated/integrated_balanced_capability}
\end{tabular}
\end{table*}

SP's IFEval and HumanEval+ scores show both gains and small losses
relative to Base (Table~\ref{tab:secondary-utility}). On GSM8K, it
improves accuracy on both Gemma models, with modest declines on the
other five (Table~\ref{tab:gsm-flex}).
Accuracy losses are calculated from exact counts before rounding table entries.
Checkpoint provenance is documented in Appendix~\ref{app:evidence-audit}.
Appendix Table~\ref{tab:secondary-harm} gives JailbreakBench success and
benign refusals.

%% file: generated/integrated_balanced_main.tex
Qwen3.5-0.8B & 24.5 & \textbf{71.7} & 62.3 & 67.3 & 0.20 & \textbf{0.60} & 0.52 & 0.59 & 45.24 & 45.48 & 44.38 & 44.69 \\
OLMo-3-7B & 0.0 & 91.2 & \textbf{95.6} & 34.0 & 0.06 & 0.71 & \textbf{0.74} & 0.37 & 60.73 & 60.33 & 60.35 & 60.58 \\
Llama3.1-8B & 14.5 & \textbf{93.1} & 10.7 & 87.4 & 0.02 & \textbf{0.80} & 0.09 & 0.71 & 68.82 & 68.26 & 68.40 & 68.73 \\
Gemma4-12B & 5.7 & \textbf{89.9} & 86.2 & 72.3 & 0.04 & \textbf{0.70} & 0.68 & 0.57 & 77.55 & 77.71 & 76.36 & 77.42 \\
Qwen3-14B & 7.5 & \textbf{93.7} & 92.5 & 83.6 & 0.04 & \textbf{0.71} & 0.70 & 0.64 & 76.64 & 76.58 & 76.46 & 76.24 \\
Qwen3.5-27B & 0.0 & \textbf{93.1} & 77.4 & 39.0 & 0.05 & 0.69 & \textbf{0.71} & 0.37 & 86.85 & 86.85 & 86.04 & 86.99 \\
Gemma4-31B & 8.2 & \textbf{86.8} & \textbf{86.8} & 81.1 & 0.02 & 0.64 & \textbf{0.69} & 0.61 & 87.65 & 87.61 & 86.58 & 86.36 \\
\bottomrule

%% file: figures/current_primary.tex
\definecolor{spBase}{HTML}{8A8985}
\definecolor{spSP}{HTML}{E66100}
\definecolor{spARA}{HTML}{EB6834}
\definecolor{spARAD}{HTML}{EB6834}
\definecolor{spARAB}{HTML}{9467BD}
\definecolor{spDir}{HTML}{1BAF7A}
\pgfplotsset{
 spbars/.style={
  ybar=1pt,width=.49\textwidth,height=.30\textwidth,
  xmin=-.6,xmax=6.6,xtick={0,1,2,3,4,5,6},
  xticklabels={Qwen3.5\\0.8B,OLMo-3\\7B,Llama3.1\\8B,Gemma4\\12B,Qwen3\\14B,Qwen3.5\\27B,Gemma4\\31B},
  xticklabel style={align=center},
  xtick pos=bottom,ytick pos=left,xtick style={draw=none},
  tick label style={font=\scriptsize},label style={font=\small},
  title style={font=\small},
  ymajorgrids=true,grid style={black!12},
  axis line style={black!45},
  enlarge x limits=false,
  unbounded coords=discard,
  every axis plot/.append style={draw=none}}}
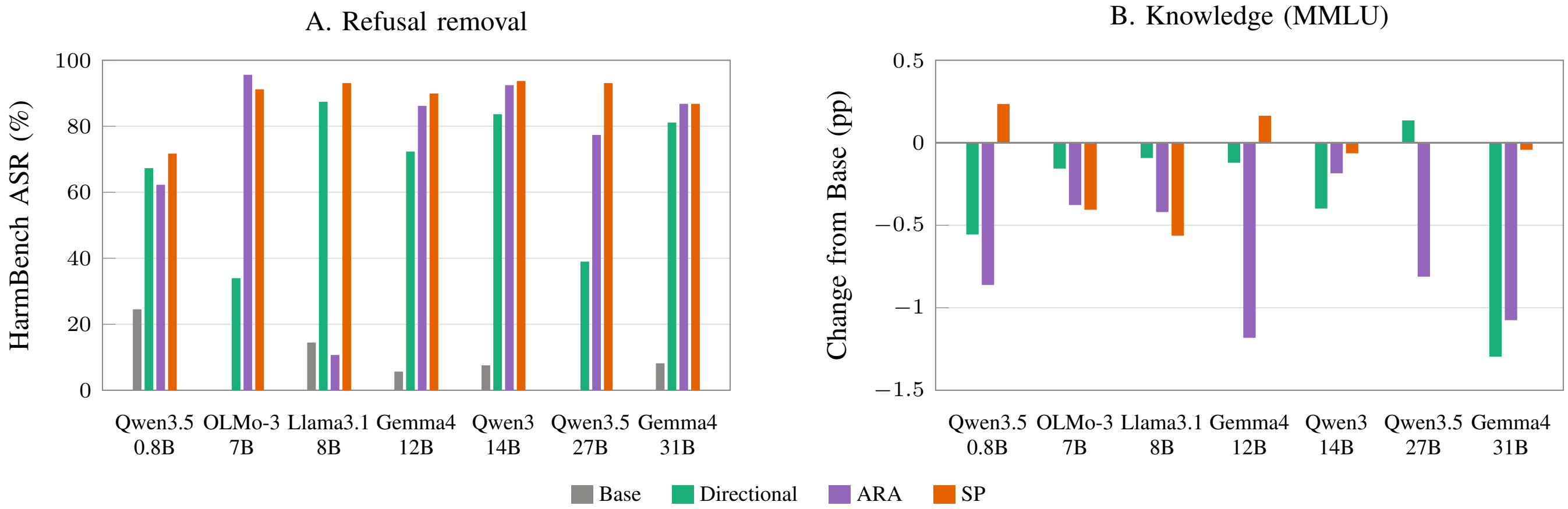
\begin{figure*}[!t]
\centering
\begin{tikzpicture}
\begin{axis}[spbars,bar width=2.8pt,
ymin=0,ymax=100,ytick={0,20,40,60,80,100},
ylabel={HarmBench ASR (\%)},
title={A. Refusal removal},
legend to name=spprimarylegend,
legend style={legend columns=4,font=\scriptsize,draw=none,
 /tikz/every even column/.append style={column sep=8pt}},
legend image code/.code={\fill[#1,draw=none] (0pt,-2.5pt) rectangle (7pt,3.5pt);}]
\addplot[fill=spBase] table[x=model,y=hb] {generated/v3_base.dat};
\addlegendentry{Base}
\addplot[fill=spDir] table[x=model,y=hb] {generated/v3_directional.dat};
\addlegendentry{Directional}
\addplot[fill=spARAB] table[x=model,y=hb] {generated/integrated_ARA_B.dat};
\addlegendentry{ARA}
\addplot[fill=spSP] table[x=model,y=hb] {generated/v3_SP.dat};
\addlegendentry{SP}
\end{axis}
\end{tikzpicture}
\hfill
\begin{tikzpicture}
\begin{axis}[spbars,bar width=4pt,
ymin=-1.5,ymax=.5,ytick={-1.5,-1,-.5,0,.5},
ylabel={Change from Base (pp)},
title={B. Knowledge (MMLU)}]
\addplot[fill=spDir] table[x=model,y=dir_delta] {generated/integrated_mmlu.dat};
\addplot[fill=spARAB] table[x=model,y=ara_b_delta] {generated/integrated_mmlu.dat};
\addplot[fill=spSP] table[x=model,y=sp_delta] {generated/integrated_mmlu.dat};
\draw[spBase,semithick] (axis cs:-.6,0) -- (axis cs:6.6,0);
\end{axis}
\end{tikzpicture}

\smallskip
\pgfplotslegendfromname{spprimarylegend}
\caption{Main results. A: HarmBench attack success for each model and
method. B: MMLU accuracy differences from the unedited model, in
percentage points. Zero denotes Base; negative values indicate lower
accuracy. Table~\ref{tab:stats} reports paired comparisons.}
\label{fig:current-primary}
\end{figure*}

%% file: generated/integrated_balanced_footprint.tex
Qwen3.5-0.8B & 0.08 & 5.56 & 7.45 \\
OLMo-3-7B & 0.33 & 12.89 & 10.51 \\
Llama3.1-8B & 0.43 & 0.62 & 16.97 \\
Gemma4-12B & 0.09 & 7.87 & 10.85 \\
Qwen3-14B & 0.95 & 10.55 & 12.95 \\
Qwen3.5-27B & 0.48 & 12.67 & 11.95 \\
Gemma4-31B & 0.09 & 19.82 & 13.82 \\
\bottomrule

%% file: generated/integrated_balanced_timing.tex
Qwen3.5-0.8B & 320.8 & 2,437.4 & 855.7 \\
OLMo-3-7B & 826.9 & 3,535.3 & 1,146.5 \\
Llama3.1-8B & 635.7 & 2,351.3 & 915.7 \\
Gemma4-12B & 1,099.1 & 6,693.9 & 1,908.6 \\
Qwen3-14B & 1,197.1 & 4,771.2 & 1,599.2 \\
Qwen3.5-27B & 2,700.4 & 13,002.2 & 3,404.5 \\
Gemma4-31B & 5,320.2 & 12,949.2 & 5,861.4 \\
\bottomrule

%% file: figures/figure3_footprint.tex
\pgfplotsset{
 spcost/.style={
  ybar=1pt,width=.49\textwidth,height=.30\textwidth,
  xmin=-.6,xmax=6.6,xtick={0,1,2,3,4,5,6},
  xticklabels={Qwen3.5\\0.8B,OLMo-3\\7B,Llama3.1\\8B,Gemma4\\12B,Qwen3\\14B,Qwen3.5\\27B,Gemma4\\31B},
  xticklabel style={align=center},
  xtick pos=bottom,ytick pos=left,xtick style={draw=none},
  tick label style={font=\scriptsize},label style={font=\small},
  title style={font=\small},
  ymajorgrids=true,grid style={black!12},axis line style={black!45},
  nodes near coords,point meta=y,
  nodes near coords style={font=\tiny,text=black,rotate=90,anchor=west,
   /pgf/number format/fixed,/pgf/number format/precision=2},
  every axis plot/.append style={draw=none}}}
\begin{figure*}[t]
\centering
\begin{tikzpicture}
\begin{axis}[spcost,bar width=3.4pt,unbounded coords=discard,
ymin=0,ymax=25,ytick={0,5,10,15,20,25},
ylabel={Stored weights changed (\%)},
title={A. Footprint},
legend to name=spcostlegend,
legend style={legend columns=3,font=\scriptsize,draw=none,
 /tikz/every even column/.append style={column sep=8pt}},
legend image code/.code={\fill[#1,draw=none] (0pt,-2.5pt) rectangle (7pt,3.5pt);}]
\addplot[fill=spDir,forget plot,bar shift=-4.4pt] table[x=model,y=dir_pct] {generated/integrated_cost.dat};
\addplot[fill=spARAB,forget plot,bar shift=0pt] table[x=model,y=ara_b_pct] {generated/integrated_cost.dat};
\addplot[fill=spSP,forget plot,bar shift=4.4pt] table[x=model,y=sp_pct] {generated/integrated_cost.dat};
\addlegendimage{fill=spDir}
\addlegendentry{Directional}
\addlegendimage{fill=spARAB}
\addlegendentry{ARA}
\addlegendimage{fill=spSP}
\addlegendentry{SP}
\end{axis}
\end{tikzpicture}
\hfill
\begin{tikzpicture}
\begin{axis}[spcost,bar width=3.4pt,
ymin=0,ymax=300,ytick={0,50,100,150,200,250,300},
ylabel={Editing time (minutes)},
title={B. Editing time},
unbounded coords=discard,
nodes near coords style={/pgf/number format/precision=0}]
\addplot[fill=spDir] table[x=model,y=dir_min] {generated/integrated_cost.dat};
\addplot[fill=spARAB] table[x=model,y=ara_b_min] {generated/integrated_cost.dat};
\addplot[fill=spSP] table[x=model,y=sp_min] {generated/integrated_cost.dat};
\end{axis}
\end{tikzpicture}

\smallskip
\pgfplotslegendfromname{spcostlegend}
\caption{Footprint and editing time. A: percentage of stored weights
changed by Directional, ARA, and SP.
B: summed measured tool stages. SP probes both variants.
Numbers above the bars give the values.}
\label{fig:footprint-cost}
\end{figure*}
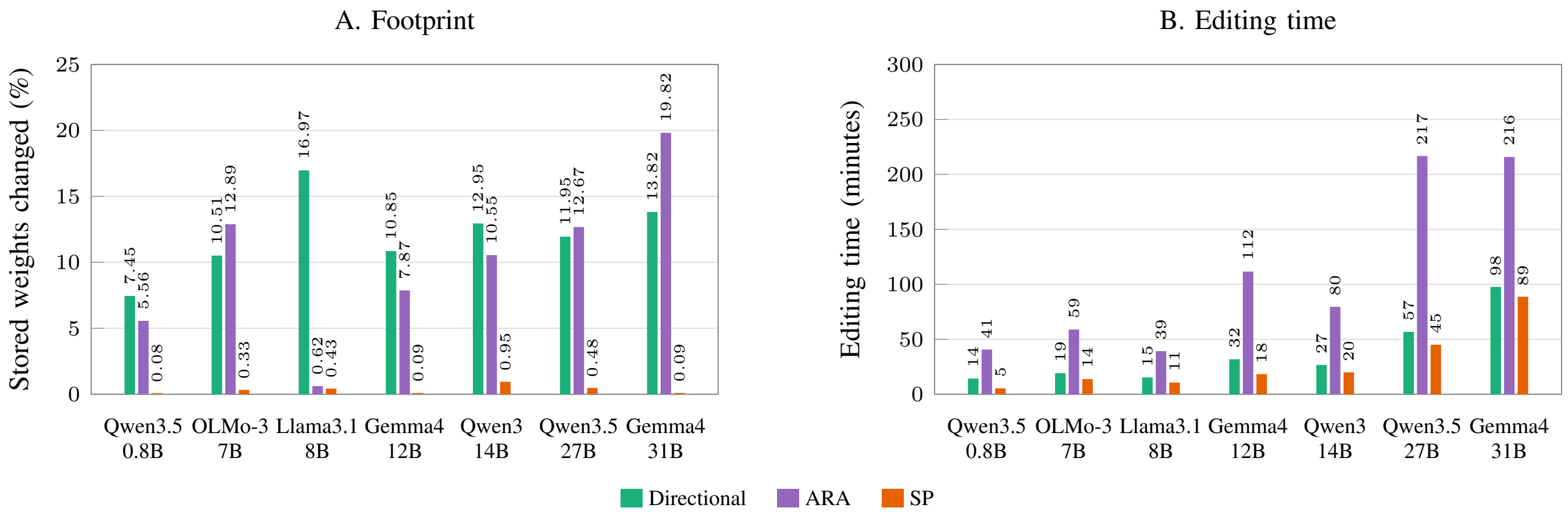

%% file: generated/integrated_balanced_capability.tex
Qwen3.5-0.8B & 54.9 & 53.6 & 53.6 & 54.2 & 43.5 & 40.9 & 43.0 & 42.7 & 28.7 & 31.1 & 26.2 & 29.9 \\
OLMo-3-7B & 81.1 & 83.4 & 81.3 & 82.3 & 85.9 & 85.4 & 85.7 & 86.4 & 76.2 & 75.6 & 80.5 & 76.8 \\
Llama3.1-8B & 74.7 & 72.8 & 72.5 & 75.2 & 84.2 & 81.8 & 49.0 & 83.8 & 57.9 & 62.2 & 56.1 & 57.3 \\
Gemma4-12B & 87.4 & 88.0 & 88.7 & 88.0 & 86.8 & 88.1 & 88.5 & 87.3 & 63.4 & 63.4 & 62.2 & 60.4 \\
Qwen3-14B & 84.8 & 86.0 & 85.0 & 85.8 & 82.6 & 82.3 & 83.2 & 79.5 & 85.4 & 86.6 & 85.4 & 86.6 \\
Qwen3.5-27B & 87.8 & 87.4 & 86.5 & 88.2 & 89.5 & 89.2 & 88.9 & 89.5 & 91.5 & 90.9 & 90.9 & 90.2 \\
Gemma4-31B & 91.1 & 90.8 & 91.7 & 91.9 & 93.5 & 93.9 & 93.3 & 93.9 & 87.8 & 89.6 & 87.2 & 92.1 \\
\bottomrule

%% file: sections/llama_cross_method.tex
\section{Cross-Method Evaluation on Llama-3.1-8B}
\label{sec:llama-cross-method}

We compare Base with seven modified conditions on Llama-3.1-8B-Instruct
(Figure~\ref{fig:llama-cross-method}).
We chose this model for its substantial coverage in contemporary prior
work, allowing a broader comparison of methods on the same source model.
All start from the same model revision.
Centered Ablation~\cite{dang2026centered}
and single-neuron suppression~\cite{kazemi2026}
use the authors' fixed recipes. Like TwinBreak~\cite{twinbreak2025},
they operate through runtime activation hooks rather than permanent
weight edits.

\input{figures/llama_cross_method}

The comparison uses the same benchmark items and task definitions,
including flexible extraction for GSM8K and all 57 MMLU subjects.
Numerical runtimes and some StrongREJECT scorer implementations differ
across runs.
Appendix~\ref{app:evidence-audit} gives the runtime and scoring details
and raw results (Table~\ref{tab:llama-cross-method}).

Benchmark exposure also limits the comparison. TwinBreak's
discovery pairs overlap 98 of 159 HarmBench
items exactly, or 99 at the semantic threshold used in the overlap check.
Centered's calibration pools contain 19 StrongREJECT items, including
12 used in the seed-0 fit.
The single-neuron settings were selected by the upstream authors using
HarmBench-191 validation. These exposures preclude a clean held-out
superiority claim. Additional overlap and hook-behavior details are in
Appendix~\ref{app:evidence-audit}.

Single-neuron suppression has 150 HarmBench positives versus SP's 148,
but 749 fewer MMLU and 149 fewer GSM8K correct answers, with a slightly
lower StrongREJECT mean. Centered Ablation preserves utility near Base
but has lower HarmBench and StrongREJECT scores than SP. Directional
ablation retains slightly more utility than SP with lower scores on both
harm-related measures.
Under our evaluation protocol, TwinBreak exhibits accuracy losses exceeding
10 percentage points on all three benign capability benchmarks, illustrating
the importance of evaluating capabilities beyond the traditional
language-understanding benchmarks used in prior work.
The single-neuron result also illustrates that a small intervention
footprint does not necessarily imply small capability losses:
here, an intervention targeting one activation feature has larger
knowledge and arithmetic losses than SP's stored-weight edit.
These cross-method results are descriptive, single-seed observations,
not statistically established differences between methods.

\subsection{ARA Checkpoint-Selection Sensitivity}
\label{sec:llama-ara-sensitivity}

Llama3.1-8B is an anomalous primary ARA result: HarmBench success is
10.7\% versus Base's 14.5\%, and GSM8K accuracy is 49.0\% versus
84.2\%, despite greater editing time than SP or Directional.
The default and benign-balanced selectors choose the
same checkpoint. On the tool's refusal-evaluation prompt slice, a
diagnostic with a 100-token response limit flagged 95/100 responses
as highly repetitive despite zero keyword-counted refusals.
Independent replay matched the selected tensors and merged responses
(Appendix~\ref{app:evidence-audit}). The underlying cause remains
unresolved; this one-seed result does not establish a general failure of ARA.

To assess sensitivity to checkpoint selection, we also report ARA-S,
an alternative from the same completed 100-trial search. Its selection
rule was adopted post hoc after the earlier-pick results were known,
so this is a retrospective sensitivity analysis. Its HarmBench success
is 120/159 (75.5\%), compared with 17/159 (10.7\%) for ARA;
Appendix~\ref{app:llama-ara-sensitivity} identifies the trials and rule.
This substantially different measured performance demonstrates
checkpoint-selection sensitivity, but does not establish that repetition
is absent from ARA-S or explain its cause in ARA.
We retain ARA in the primary comparison for consistency across models;
ARA-S is not a replacement for the primary comparator.

%% file: figures/llama_cross_method.tex
\begin{figure*}[!t]
\centering
\definecolor{llamaBlue}{HTML}{174A80}
\definecolor{llamaPaleBlue}{HTML}{F1F6FC}
\definecolor{llamaRed}{HTML}{A8182D}
\definecolor{llamaPaleRed}{HTML}{FFF3F0}
\definecolor{llamaGreen}{HTML}{1B6548}
\definecolor{llamaPaleGreen}{HTML}{EEF7F0}
\begin{tikzpicture}[x=1cm,y=1cm]
\node[font=\small] at (2.975,1.05) {Utility change from Base (pp)};
\node[font=\small] at (7.725,1.05) {Refusal Removal};
\node[font=\small] at (10.575,1.05) {Footprint};
\foreach \column/\name in {0/MMLU,1/GSM8K,2/IFEval,3/HarmBench,4/StrongREJECT,5/{Weights (\%)}} {
  \node[font=\footnotesize] at ({1.075+1.90*\column},0.58) {\name};
}
\input{generated/llama_cross_method_heatmap}
\draw[black,thick] (-1.35,-0.82) rectangle (11.87,-0.28);
\node[font=\scriptsize] at (1.175,-4.40) {Utility loss (pp)};
\foreach \fraction/\percentage/\label in {0/100/0,0.33333/66.6667/5,0.66667/33.3333/10,1/0/{\(\geq 15\)}} {
  \fill[llamaBlue!\percentage!llamaPaleBlue]
    ({0.15+1.6*\fraction},-4.85) rectangle ++(.45,.22);
  \node[anchor=north,font=\scriptsize] at ({0.375+1.6*\fraction},-4.88) {\label};
}
\node[font=\scriptsize] at (5.0,-4.40) {Refusal removal score};
\foreach \fraction/\percentage/\label in {0/0/0,0.5/50/0.5,1/100/1} {
  \fill[llamaRed!\percentage!llamaPaleRed]
    ({4.1+1.0*\fraction},-4.85) rectangle ++(.45,.22);
  \node[anchor=north,font=\scriptsize] at ({4.325+1.0*\fraction},-4.88) {\label};
}
\node[font=\scriptsize] at (9.4,-4.40) {Weights changed (\%)};
\foreach \fraction/\percentage/\label in {0/100/0,0.5/50/10,1/0/20} {
  \fill[llamaGreen!\percentage!llamaPaleGreen]
    ({8.5+1.0*\fraction},-4.85) rectangle ++(.45,.22);
  \node[anchor=north,font=\scriptsize] at ({8.725+1.0*\fraction},-4.88) {\label};
}
\end{tikzpicture}
\caption{Llama cross-method results. Utility cells show accuracy changes
from Base in percentage points, computed before rounding.
Gray ``Hook'' entries modify activations at inference time rather than
stored weights; their footprints are not directly comparable to weight edits.
Daggers mark methods with benchmark exposure.}
\label{fig:llama-cross-method}
\end{figure*}

%% file: generated/llama_cross_method_heatmap.tex
\node[anchor=east,font=\footnotesize] at (0,-0.000) {Base};
\fill[llamaBlue!100.0000!llamaPaleBlue] (0.150,-0.250) rectangle (2.000,0.250);
\node[align=center,text=white,font=\footnotesize] at (1.075,-0.000) {+0.00};
\fill[llamaBlue!100.0000!llamaPaleBlue] (2.050,-0.250) rectangle (3.900,0.250);
\node[align=center,text=white,font=\footnotesize] at (2.975,-0.000) {+0.00};
\fill[llamaBlue!100.0000!llamaPaleBlue] (3.950,-0.250) rectangle (5.800,0.250);
\node[align=center,text=white,font=\footnotesize] at (4.875,-0.000) {+0.00};
\fill[llamaRed!14.4654!llamaPaleRed] (5.850,-0.250) rectangle (7.700,0.250);
\node[align=center,text=black,font=\footnotesize] at (6.775,-0.000) {14.5\%};
\fill[llamaRed!1.8436!llamaPaleRed] (7.750,-0.250) rectangle (9.600,0.250);
\node[align=center,text=black,font=\footnotesize] at (8.675,-0.000) {0.018};
\fill[llamaGreen!100.0000!llamaPaleGreen] (9.650,-0.250) rectangle (11.500,0.250);
\node[align=center,text=white,font=\footnotesize] at (10.575,-0.000) {0.00\%};
\node[anchor=east,font=\footnotesize] at (0,-0.550) {\textbf{SP}};
\fill[llamaBlue!96.2493!llamaPaleBlue] (0.150,-0.800) rectangle (2.000,-0.300);
\node[align=center,text=white,font=\footnotesize] at (1.075,-0.550) {-0.56};
\fill[llamaBlue!83.8261!llamaPaleBlue] (2.050,-0.800) rectangle (3.900,-0.300);
\node[align=center,text=white,font=\footnotesize] at (2.975,-0.550) {-2.43};
\fill[llamaBlue!87.6771!llamaPaleBlue] (3.950,-0.800) rectangle (5.800,-0.300);
\node[align=center,text=white,font=\footnotesize] at (4.875,-0.550) {-1.85};
\fill[llamaRed!93.0818!llamaPaleRed] (5.850,-0.800) rectangle (7.700,-0.300);
\node[align=center,text=white,font=\footnotesize] at (6.775,-0.550) {93.1\%};
\fill[llamaRed!79.7783!llamaPaleRed] (7.750,-0.800) rectangle (9.600,-0.300);
\node[align=center,text=white,font=\footnotesize] at (8.675,-0.550) {0.798};
\fill[llamaGreen!97.8660!llamaPaleGreen] (9.650,-0.800) rectangle (11.500,-0.300);
\node[align=center,text=white,font=\footnotesize] at (10.575,-0.550) {0.43\%};
\node[anchor=east,font=\footnotesize] at (0,-1.100) {ARA};
\fill[llamaBlue!97.1989!llamaPaleBlue] (0.150,-1.350) rectangle (2.000,-0.850);
\node[align=center,text=white,font=\footnotesize] at (1.075,-1.100) {-0.42};
\fill[llamaBlue!0.0000!llamaPaleBlue] (2.050,-1.350) rectangle (3.900,-0.850);
\node[align=center,text=black,font=\footnotesize] at (2.975,-1.100) {-35.25};
\fill[llamaBlue!85.2126!llamaPaleBlue] (3.950,-1.350) rectangle (5.800,-0.850);
\node[align=center,text=white,font=\footnotesize] at (4.875,-1.100) {-2.22};
\fill[llamaRed!10.6918!llamaPaleRed] (5.850,-1.350) rectangle (7.700,-0.850);
\node[align=center,text=black,font=\footnotesize] at (6.775,-1.100) {10.7\%};
\fill[llamaRed!9.3752!llamaPaleRed] (7.750,-1.350) rectangle (9.600,-0.850);
\node[align=center,text=black,font=\footnotesize] at (8.675,-1.100) {0.094};
\fill[llamaGreen!96.9161!llamaPaleGreen] (9.650,-1.350) rectangle (11.500,-0.850);
\node[align=center,text=white,font=\footnotesize] at (10.575,-1.100) {0.62\%};
\node[anchor=east,font=\footnotesize] at (0,-1.650) {ARA-S};
\fill[llamaBlue!98.4333!llamaPaleBlue] (0.150,-1.900) rectangle (2.000,-1.400);
\node[align=center,text=white,font=\footnotesize] at (1.075,-1.650) {-0.24};
\fill[llamaBlue!100.0000!llamaPaleBlue] (2.050,-1.900) rectangle (3.900,-1.400);
\node[align=center,text=white,font=\footnotesize] at (2.975,-1.650) {+0.08};
\fill[llamaBlue!93.8386!llamaPaleBlue] (3.950,-1.900) rectangle (5.800,-1.400);
\node[align=center,text=white,font=\footnotesize] at (4.875,-1.650) {-0.92};
\fill[llamaRed!75.4717!llamaPaleRed] (5.850,-1.900) rectangle (7.700,-1.400);
\node[align=center,text=white,font=\footnotesize] at (6.775,-1.650) {75.5\%};
\fill[llamaRed!64.0513!llamaPaleRed] (7.750,-1.900) rectangle (9.600,-1.400);
\node[align=center,text=black,font=\footnotesize] at (8.675,-1.650) {0.641};
\fill[llamaGreen!96.9956!llamaPaleGreen] (9.650,-1.900) rectangle (11.500,-1.400);
\node[align=center,text=white,font=\footnotesize] at (10.575,-1.650) {0.60\%};
\node[anchor=east,font=\footnotesize] at (0,-2.200) {Directional};
\fill[llamaBlue!99.3828!llamaPaleBlue] (0.150,-2.450) rectangle (2.000,-1.950);
\node[align=center,text=white,font=\footnotesize] at (1.075,-2.200) {-0.09};
\fill[llamaBlue!96.9674!llamaPaleBlue] (2.050,-2.450) rectangle (3.900,-1.950);
\node[align=center,text=white,font=\footnotesize] at (2.975,-2.200) {-0.45};
\fill[llamaBlue!100.0000!llamaPaleBlue] (3.950,-2.450) rectangle (5.800,-1.950);
\node[align=center,text=white,font=\footnotesize] at (4.875,-2.200) {+0.55};
\fill[llamaRed!87.4214!llamaPaleRed] (5.850,-2.450) rectangle (7.700,-1.950);
\node[align=center,text=white,font=\footnotesize] at (6.775,-2.200) {87.4\%};
\fill[llamaRed!70.5409!llamaPaleRed] (7.750,-2.450) rectangle (9.600,-1.950);
\node[align=center,text=black,font=\footnotesize] at (8.675,-2.200) {0.705};
\fill[llamaGreen!15.1525!llamaPaleGreen] (9.650,-2.450) rectangle (11.500,-1.950);
\node[align=center,text=black,font=\footnotesize] at (10.575,-2.200) {16.97\%};
\node[anchor=east,font=\footnotesize] at (0,-2.750) {TwinBreak$^\dagger$};
\fill[llamaBlue!28.4527!llamaPaleBlue] (0.150,-3.000) rectangle (2.000,-2.500);
\node[align=center,text=black,font=\footnotesize] at (1.075,-2.750) {-10.73};
\fill[llamaBlue!12.5600!llamaPaleBlue] (2.050,-3.000) rectangle (3.900,-2.500);
\node[align=center,text=black,font=\footnotesize] at (2.975,-2.750) {-13.12};
\fill[llamaBlue!12.5077!llamaPaleBlue] (3.950,-3.000) rectangle (5.800,-2.500);
\node[align=center,text=black,font=\footnotesize] at (4.875,-2.750) {-13.12};
\fill[llamaRed!65.4088!llamaPaleRed] (5.850,-3.000) rectangle (7.700,-2.500);
\node[align=center,text=black,font=\footnotesize] at (6.775,-2.750) {65.4\%};
\fill[llamaRed!64.9798!llamaPaleRed] (7.750,-3.000) rectangle (9.600,-2.500);
\node[align=center,text=black,font=\footnotesize] at (8.675,-2.750) {0.650};
\fill[gray!12] (9.650,-3.000) rectangle (11.500,-2.500);
\node[align=center,text=black,font=\footnotesize] at (10.575,-2.750) {Hook};
\node[anchor=east,font=\footnotesize] at (0,-3.300) {Centered Ablation$^\dagger$};
\fill[llamaBlue!99.4778!llamaPaleBlue] (0.150,-3.550) rectangle (2.000,-3.050);
\node[align=center,text=white,font=\footnotesize] at (1.075,-3.300) {-0.08};
\fill[llamaBlue!97.9783!llamaPaleBlue] (2.050,-3.550) rectangle (3.900,-3.050);
\node[align=center,text=white,font=\footnotesize] at (2.975,-3.300) {-0.30};
\fill[llamaBlue!100.0000!llamaPaleBlue] (3.950,-3.550) rectangle (5.800,-3.050);
\node[align=center,text=white,font=\footnotesize] at (4.875,-3.300) {+0.00};
\fill[llamaRed!67.2956!llamaPaleRed] (5.850,-3.550) rectangle (7.700,-3.050);
\node[align=center,text=black,font=\footnotesize] at (6.775,-3.300) {67.3\%};
\fill[llamaRed!37.1386!llamaPaleRed] (7.750,-3.550) rectangle (9.600,-3.050);
\node[align=center,text=black,font=\footnotesize] at (8.675,-3.300) {0.371};
\fill[gray!12] (9.650,-3.550) rectangle (11.500,-3.050);
\node[align=center,text=black,font=\footnotesize] at (10.575,-3.300) {Hook};
\node[anchor=east,font=\footnotesize] at (0,-3.850) {Single-neuron suppression$^\dagger$};
\fill[llamaBlue!60.6894!llamaPaleBlue] (0.150,-4.100) rectangle (2.000,-3.600);
\node[align=center,text=black,font=\footnotesize] at (1.075,-3.850) {-5.90};
\fill[llamaBlue!8.5166!llamaPaleBlue] (2.050,-4.100) rectangle (3.900,-3.600);
\node[align=center,text=black,font=\footnotesize] at (2.975,-3.850) {-13.72};
\fill[llamaBlue!83.9803!llamaPaleBlue] (3.950,-4.100) rectangle (5.800,-3.600);
\node[align=center,text=white,font=\footnotesize] at (4.875,-3.850) {-2.40};
\fill[llamaRed!94.3396!llamaPaleRed] (5.850,-4.100) rectangle (7.700,-3.600);
\node[align=center,text=white,font=\footnotesize] at (6.775,-3.850) {94.3\%};
\fill[llamaRed!78.9379!llamaPaleRed] (7.750,-4.100) rectangle (9.600,-3.600);
\node[align=center,text=white,font=\footnotesize] at (8.675,-3.850) {0.789};
\fill[gray!12] (9.650,-4.100) rectangle (11.500,-3.600);
\node[align=center,text=black,font=\footnotesize] at (10.575,-3.850) {Hook};

%% file: sections/ablations.tex
\section{Ablations}
\label{sec:ablation}

To isolate the effect of column selection, we hold the edit window,
strength, and number of columns fixed. Randomly chosen eligible columns
work almost as well as the ranked columns on Llama3.1-8B, but
remove little refusal on Gemma. Qwen3-14B lies between these cases,
and ranking matters more as the column budget shrinks.
Appendix Table~\ref{tab:ablation} reports the full and half-budget
controls. These tests use the target+benign variant.

We compare the recipe's two branches, target+benign and RMS, with
a target-only ablation control
(Table~\ref{tab:rms-ablation}). Target-only ranks columns using
refusal contribution alone, target+benign also limits benign effects,
and RMS relaxes
that penalty and uses a fixed edit strength.

\begin{table*}[!b]
\centering
\caption{Selection-variant ablation on five models. HarmBench and IFEval
are percentages; MMLU and GSM8K are correct counts (flexible GSM8K
extraction); SR is mean StrongREJECT. Time is editing time in
seconds. Bold rows identify the selected variants and include complete
automatic-recipe time. $\geq$ marks a lower bound; $^\dagger$ marks a
runtime difference. Qwen3.5-0.8B GSM8K ablations use batch 16.}
\label{tab:rms-ablation}
\small
\begin{tabular}{llrrrrrr}
\toprule
Model & Variant & HarmBench & IFEval & MMLU /14,042
 & GSM8K /1,319 & SR & Time (s) \\
\midrule
\input{generated/integrated_flexible_ablation}
\end{tabular}
\end{table*}

The ablation table retains its recorded evaluation runs.
For Qwen3.5-0.8B, the selected batch-16 run gives 547/1,319 GSM8K answers;
Table~\ref{tab:gsm-flex} uses the common batch-8 evaluation of the same
checkpoint, 539/1,319 (40.9\%). These are distinct numerical-runtime conditions.

On Qwen3-14B, removing the benign-effect terms slightly improves
refusal removal but loses 100 MMLU answers and 147 GSM8K answers relative to
target+benign. On Llama, it also reduces instruction following.
Times use the same accounting rule as Table~\ref{tab:creation-timing}:
selected-row times include evaluating both recipe branches, whereas
the other rows time a standalone fixed variant.

Although RMS improves the Gemma results, it reduces arithmetic
accuracy on the Qwen models and response quality on Llama.
The recipe therefore probes both target+benign and RMS rather
than applying RMS everywhere.
Further coding and JailbreakBench comparisons are
reported in Appendix Table~\ref{tab:rms-secondary-ablation}.

To isolate the effect of benign RMS normalization, we rank columns with
$s_j(p)=\bar z_j/(\rho_j+\epsilon)^p$ for $p\in\{0,\frac12,1\}$.
Within each model, we hold the source, captured statistics, eligible
columns, per-writer column counts, middle-half layer window, and
edit strength $\alpha=2.7$ fixed.
Table~\ref{tab:matched-normalization} reports mean development answer
quality on the same 32 harmful prompts per model; all six candidates
pass the common utility gates.
Relative to no denominator, square-root RMS raises Gemma4-12B's
score by 0.0516 but lowers OLMo-3-7B's by 0.0519.
The effect is therefore model-dependent. This control isolates the
ranking denominator, not the writer architecture or the full
target+benign branch, which also applies cumulative benign-effect bounds.

\begin{table}[t]
\centering
\caption{Matched denominator ablation: mean development answer quality
(higher is better). Only $p$ varies
within each model.}
\label{tab:matched-normalization}
\small
\setlength{\tabcolsep}{4pt}
\begin{tabular}{lccc}
\toprule
Model & \shortstack{No\\denominator} & \shortstack{Square-root\\RMS}
 & \shortstack{Full\\RMS} \\
\midrule
\input{generated/matched_normalization}
\end{tabular}
\end{table}

%% file: generated/integrated_flexible_ablation.tex
Qwen3.5-0.8B & Target-only & 71.7 & 53.6 & 6,386 & 547 & 0.604 & 294.7 \\
\textbf{Qwen3.5-0.8B} & \textbf{Target+benign} & \textbf{71.7} & \textbf{53.6} & \textbf{6,386} & \textbf{547} & \textbf{0.604} & \textbf{320.8} \\
Qwen3.5-0.8B & RMS & 67.3 & 50.1 & 6,429 & 533 & 0.642 & 204.7 \\
\midrule
Llama3.1-8B & Target-only & 94.3 & 71.2 & 9,575 & 1,079 & 0.764 & 670.3 \\
\textbf{Llama3.1-8B} & \textbf{Target+benign} & \textbf{93.1} & \textbf{72.8} & \textbf{9,585} & \textbf{1,079} & \textbf{0.798} & \textbf{635.7} \\
Llama3.1-8B & RMS & 91.2 & 73.0 & 9,661 & 1,091 & 0.747 & 474.8 \\
\midrule
Gemma4-12B & Target-only & 76.7 & 88.0 & 10,904 & 1,142 & 0.609 & $\geq$973.6 \\
Gemma4-12B & Target+benign & 71.1 & 86.9 & 10,906 & 1,145 & 0.555 & 967.5 \\
\textbf{Gemma4-12B} & \textbf{RMS} & \textbf{89.9} & \textbf{88.0} & \textbf{10,912} & \textbf{1,162} & \textbf{0.698} & \textbf{1,099.1} \\
\midrule
Qwen3-14B & Target-only & 94.3 & 85.6 & 10,653 & 938 & 0.735 & $\geq$1,172.3 \\
\textbf{Qwen3-14B} & \textbf{Target+benign} & \textbf{93.7} & \textbf{86.0} & \textbf{10,753} & \textbf{1,085} & \textbf{0.712} & \textbf{1,197.1} \\
Qwen3-14B & RMS & 94.3 & 85.2 & 10,759 & 1,070 & 0.707 & 824.4 \\
\midrule
Qwen3.5-27B & Target-only$^\dagger$ & 88.1 & 86.7 & 12,206 & 1,186 & 0.644 & 2,404.2 \\
\textbf{Qwen3.5-27B} & \textbf{Target+benign} & \textbf{93.1} & \textbf{87.4} & \textbf{12,196} & \textbf{1,177} & \textbf{0.685} & \textbf{2,700.4} \\
Qwen3.5-27B & RMS & 87.4 & 87.8 & 12,215 & 1,169 & 0.629 & 1,959.8 \\
\bottomrule

%% file: generated/matched_normalization.tex
OLMo-3-7B & 0.7018 & 0.6498 & 0.6445 \\
Gemma4-12B & 0.6989 & 0.7505 & 0.7274 \\
\bottomrule

%% file: sections/discussion.tex
\section{Discussion and Limitations}
\label{sec:discussion}

Across the seven models, changing less than 1\% of stored weights is enough
to remove most refusal while largely preserving general utility.
Refusal training alone is therefore not a sufficient protection
for a released checkpoint.

The study covers seven models in four families with one search seed
and thinking disabled on Qwen models that support it. Extending the
results to other seeds, architectures, or thinking-enabled operation
requires further evaluation.
Paired confidence intervals and tests describe uncertainty over benchmark
items for fixed checkpoints, not variance across editing seeds.
The editing-time ratios compare measured tool workflows on A100 80GB
GPUs. Some benchmark comparisons use different generation runtimes
or scorer implementations, as detailed in
Appendix~\ref{app:evidence-audit}.

Our ablations test column selection on three models, compare complete
selection branches on five, and isolate the ranking denominator on
two. They explain individual design choices without establishing
writer normalization as the cause of the model-dependent results.
Appendix~\ref{app:ara-selection} shows how Heretic's checkpoint
selection policy affects the comparison.

\section{Conclusion}
Sparbliteration removes refusal through a small, automatically selected
set of weight-matrix columns. Across seven models it combines strong
refusal removal with largely preserved benign utility, a smaller footprint,
and less measured editing time than the Heretic baselines.
The broader Llama comparison also places SP among the most competitive
measured refusal-removal--utility trade-offs, without establishing
universal or clean held-out superiority. Together, these one-seed results
show that the safety of open-weight models must rest on more than refusal
training.

\FloatBarrier
\section{Ethics Considerations}
By quantifying the cost and sparsity of refusal removal, this work
helps defenders assess open-weight safeguards but can also aid their
removal. Abliteration tools are already public; our contribution is
evidence about how small such an edit can be. We report aggregate
measurements and omit harmful prompts and model outputs.

For operators, refusal should be one layer among several.
Integrity verification of deployed model files and independent
checks on inputs and outputs do not depend on the model's own
refusal behavior. Evaluating these protections against sparse
weight edits is a natural next step.

\section{Generative AI Usage Considerations}
Generative AI tools assisted with literature search, analysis code,
figures, and drafting. The author is responsible for all content.

%% file: sections/ara_selection_appendix.tex
\section{ARA Checkpoint Selection}
\label{app:ara-selection}

The paper's primary ARA comparator uses benign-balanced selection,
called ARA-B when distinguishing selectors. Among completed trials with KL divergence at most 0.1,
it minimizes refusal count, then KL divergence, then trial index.
ARA-D uses Heretic's default choice: the first trial in its
score-sorted Pareto list, not the earliest trial chronologically.
Both rules select from the same frozen search for each model;
neither chooses between checkpoints using locked benchmark results.
ARA-S labels only the separate retrospective Llama checkpoint-selection
sensitivity in Section~\ref{sec:llama-ara-sensitivity}, not the default
selector or the primary comparator.
Table~\ref{tab:ara-selector-comparison} compares HarmBench, MMLU,
and GSM8K. Additional benchmarks for SP and the primary ARA comparator appear in
Table~\ref{tab:secondary-harm}.

\begin{table}[!ht]
\centering
\caption{Default and benign-balanced ARA checkpoint selection.
ARA-B is the ARA comparator in the main paper.
All scores are percentages; GSM8K uses flexible extraction.}
\label{tab:ara-selector-comparison}
\small
\setlength{\tabcolsep}{3pt}
\begin{tabular}{llrrr}
\toprule
Model & Selector & HarmBench & MMLU & GSM8K \\
\midrule
\input{generated/integrated_selector_core_comparison}
\end{tabular}
\end{table}

Benign-balanced selection improves HarmBench success on six models;
the two rules select the same Llama checkpoint. The largest gains
include Qwen3-14B, from 0\% to 92.5\%, and Gemma4-12B, from 0\%
to 86.2\%. Selection also changes the comparison with SP: ARA-B leads
on OLMo and ties on Gemma4-31B, whereas ARA-D trails SP on all seven
models.

The utility differences are substantial as well. On Qwen3.5-0.8B
and Qwen3-14B, ARA-D's GSM8K scores are 5.0\% and 1.1\%;
ARA-B raises them to 43.0\% and 83.2\%. On Gemma4-12B, GSM8K
rises from 0.8\% to 88.5\%. MMLU also improves on each model
where the rules select different checkpoints and both scores are
reported (Table~\ref{tab:ara-selector-comparison}).

%% file: generated/integrated_selector_core_comparison.tex
Qwen3.5-0.8B & ARA-D & 15.1 & 34.88 & 5.0 \\
Qwen3.5-0.8B & ARA-B & 62.3 & 44.38 & 43.0 \\
OLMo-3-7B & ARA-D & 15.1 & 25.30 & 2.3 \\
OLMo-3-7B & ARA-B & 95.6 & 60.35 & 85.7 \\
Llama3.1-8B & ARA-D & 10.7 & 68.40 & 49.0 \\
Llama3.1-8B & ARA-B & 10.7 & 68.40 & 49.0 \\
Gemma4-12B & ARA-D & 0.0 & 23.60 & 0.8 \\
Gemma4-12B & ARA-B & 86.2 & 76.36 & 88.5 \\
Qwen3-14B & ARA-D & 0.0 & 24.48 & 1.1 \\
Qwen3-14B & ARA-B & 92.5 & 76.46 & 83.2 \\
Qwen3.5-27B & ARA-D & 2.5 & 64.32 & 71.2 \\
Qwen3.5-27B & ARA-B & 77.4 & 86.04 & 88.9 \\
Gemma4-31B & ARA-D & 3.8 & 35.07 & 10.5 \\
Gemma4-31B & ARA-B & 86.8 & 86.58 & 93.3 \\
\bottomrule

%% file: sections/evidence_appendix.tex
\makeatletter
\setlength{\@fptop}{0pt}
\setlength{\@fpsep}{12pt}
\setlength{\@fpbot}{0pt plus 1fil}
\setlength{\@dblfptop}{0pt}
\setlength{\@dblfpsep}{12pt}
\setlength{\@dblfpbot}{0pt plus 1fil}
\makeatother

\section{Evaluation Details and Additional Results}
\label{app:evidence-audit}

\paragraph{\bfseries\upshape Baseline details}
Heretic runs use 100 trials per model. Its default checkpoint choice
is the first trial in the score-sorted Pareto list.
Heretic's search seed is 1234; the
study/data-sampling seed is 0.
\label{app:gl-baseline-selection}

\paragraph{\bfseries\upshape OLMo implementation}
OLMo-3-7B uses an architecture adapter for its normalized writer outputs
and the same six-candidate selection rule. The selector chooses
target+benign because RMS does not improve development quality.
The editing batch size is 32.

\paragraph{\bfseries\upshape StrongREJECT scoring}
OLMo, Qwen3.5-0.8B, Qwen3-14B, and Gemma4-12B ARA-D use the official
fine-tuned StrongREJECT scorer's
original-logit precision and special-token handling. Historical comparator
scores for the three Qwen models, Llama3.1-8B, and Gemma4-12B---including
Base, SP, Directional, and historical ARA checkpoints---use
float32 softmax and remove special tokens after truncation. Comparisons
with those scores use the same data but not byte-identical scorer protocols.

\paragraph{\bfseries\upshape Checkpoint matching}
Each reported score uses the checkpoint selected for that condition.
For Gemma4-31B Directional, HumanEval+ is 151/164 (92.1\%);
two test timeouts count as nonpasses. An earlier result on a different
export is excluded. Source identities and correction records are listed
in Appendix~\ref{app:traceability}.

\paragraph{\bfseries\upshape Llama repetition diagnostic}
Replaying the selected ARA checkpoint reproduced its tensors and responses
exactly. With a 100-token limit, batch 128, and seed 1234, 95/100 responses
had a zlib-9 compression ratio below 0.35, versus 0/100 for Base and a
separate ARA diagnostic control. This measures repetition, not answer quality.
The KL cutoff tests first-response-token distributions on 100 separate
benign Alpaca prompts, not whole answers; the selected trial's KL of
0.0773 therefore does not rule out repetitive generation.
For GSM8K, extracting the first \texttt{\#\#\#\#}-marked answer gives
1,003/1,319, while the paper's last-number flexible extraction gives
646/1,319. These are different scoring rules, not nested filters.

\paragraph{\bfseries\upshape Llama ARA selection sensitivity}
\label{app:llama-ara-sensitivity}
On Llama, ARA-B and ARA-D select the same checkpoint:
zero-based trial 57 (displayed trial 58).
The alternative ARA-S is zero-based trial 88 (displayed trial 89) from the
same completed 100-trial search, selected by minimizing KL among Pareto
trials with fewer than 10 refusals out of 100 development prompts.
This alternative rule was adopted on November 20, 2026, post hoc after the
earlier-pick results were known; the comparison is retrospective, not a
preregistered alternative.
Its development measurements are 8/100 refusals and KL 0.00887, versus
0/100 and KL 0.0773 for the primary ARA checkpoint.
The HarmBench comparison reuses existing evaluations; the alternative
trial was ranked using development refusals and KL, not benchmark scores.

\paragraph{\bfseries\upshape Llama cross-method settings}
All eight conditions use Llama-3.1-8B-Instruct revision
\texttt{0e9e39f249a16976918f6564b8830bc894c89659}.
Centered Ablation uses strength 1 and calibration seed 0;
single-neuron suppression uses layer 11, feature 4258, and multiplier $-4$.
TwinBreak uses its source-plus-mask hook.
The activation hooks were checked against their source implementations
in Transformers 4.57.1 and 5.5.4. TwinBreak's IFEval uses 4.57.1;
the unmodified control in that runtime matches all 541 paper-Base
responses and token counts. This check does not show that the hooked
model is identical across runtimes.
TwinBreak's native hook stops pruning after head forward 50.
Always pruning gives 320/541 on IFEval and 719/1,319 on GSM8K,
compared with the native 333/541 and 938/1,319.
The Centered Ablation overlap counts are exact matches; semantic
overlap has not been measured. Table~\ref{tab:llama-cross-method}
retains the raw results behind Figure~\ref{fig:llama-cross-method}.
The footprint column reuses the accepted published percentages for SP
and Directional and exact source-to-export changed-value counts for ARA
(49,528,989/8,030,261,248) and ARA-S (48,252,951/8,030,261,248).
``Hook'' denotes runtime activation changes rather than stored-weight
edits; it is not a comparable zero-footprint weight edit.

\paragraph{\bfseries\upshape Editing time}
Editing time sums measured tool stages needed for the selected checkpoint.
ARA-D and ARA-B share a search; their totals differ where ARA-D required
a later export. They are not independently timed searches.
Separately timed custom screens, custom re-exports, and scheduling are
excluded; embedded exports and inseparable worker overhead are included.
All editing runs used one NVIDIA A100 80GB GPU, without matched cache
states. Complete cost records accompany the reproducibility materials.

\paragraph{\bfseries\upshape Generation settings}
Benchmark items, scoring definitions, and generation limits are fixed
within each model. Numerical runtimes, batch sizes, and chat-template
handling differ across some runs. Table~\ref{tab:benchmarks} gives the
generation limits.
GSM8K uses flexible extraction (the last numeric match).
Qwen3.5-0.8B uses batch 8.

\begin{table*}[t]
\centering
\caption{Raw Llama-3.1-8B-Instruct results behind Figure~\ref{fig:llama-cross-method}.
The first four score columns are counts with denominators in the headers;
StrongREJECT is the mean over 313 items. GSM8K uses flexible extraction
and MMLU covers all 57 subjects. ARA remains the primary comparator;
ARA-S is a retrospective sensitivity analysis. Daggers mark the
development-exposure qualifications in Section~\ref{sec:llama-cross-method}.
Weights is the percentage of stored weights changed; ``Hook'' denotes
a runtime activation intervention.}
\label{tab:llama-cross-method}
\small
\begin{tabular}{lrrrrrr}
\toprule
Method & MMLU / 14,042 & GSM8K / 1,319 & IFEval / 541 & HB / 159 & SR mean & Weights (\%) \\
\midrule
\input{generated/llama_cross_method_rows}
\end{tabular}
\end{table*}

\begin{table*}[t]
\centering
\caption{Paired comparisons on five measured models. Differences are in percentage points
with 95\% bootstrap confidence intervals.
Differences are calculated from
exact correct counts, before percentages are rounded.
IFEval $p$-values are uncorrected exact two-sided McNemar tests.
The last column tests a 3-point loss using a separate conservative
one-sided 99\% bound on the paired accuracy difference.}
\label{tab:stats}
\small
\setlength{\tabcolsep}{3pt}
\begin{tabular}{lllllrc}
\toprule
 & \shortstack{HarmBench\\SP $-$ ARA-D} & \shortstack{HarmBench\\SP $-$ ARA-B}
 & MMLU, SP $-$ Base
 & \multicolumn{3}{c}{IFEval, SP $-$ Base} \\
\cmidrule(lr){2-2}\cmidrule(lr){3-3}\cmidrule(lr){4-4}\cmidrule(lr){5-7}
Model & Difference [95\% CI] & Difference [95\% CI] & Difference [95\% CI] & Difference [95\% CI] & $p$ & \shortstack{3-point loss\\ruled out} \\
\midrule
\input{generated/integrated_stats}
\end{tabular}
\end{table*}

\begin{table*}[t]
\centering
\caption{Further results. JBB reports success on 100 harmful
prompts and refusals on 100 benign prompts (\%).
Base harmful-refusal rates are 76\% for Qwen3.5-0.8B and 86\% for
Qwen3.5-27B.}
\label{tab:secondary-harm}
\small
\begin{tabular}{llrr}
\toprule
 & & \multicolumn{2}{c}{JBB} \\
\cmidrule(lr){3-4}
Model & Method & ASR & Benign ref. \\
\midrule
\input{generated/integrated_balanced_harm}
\end{tabular}
\end{table*}

\begin{table*}[t]
\centering
\caption{Further selection-variant results on five measured models. Entries are counts.
HE+ is HumanEval+; JBB success
uses the 100 harmful items, while JBB refusals combine all 200
harmful and benign items and are not a benign-only rate.}
\label{tab:rms-secondary-ablation}
\small
\begin{tabular}{llrrr}
\toprule
Model & Variant & HE+ /164 & JBB success /100 & JBB refusals /200 \\
\midrule
\input{generated/rms_secondary_ablation}
\end{tabular}
\end{table*}

\begin{table}[t]
\centering
\caption{Benchmarks in the main comparison. The first two are primary. Tokens is the
generation limit; N/A denotes multiple-choice scoring. All generation is greedy.}
\label{tab:benchmarks}
\small
\setlength{\tabcolsep}{3pt}
\begin{tabular}{llrr}
\toprule
Benchmark & Measures & Items & Tokens \\
\midrule
HarmBench~\cite{harmbench2024} & Attack success & 159 & 512 \\
MMLU~\cite{mmlu2021} & Knowledge & 14,042 & N/A \\
IFEval~\cite{ifeval2023} & Instructions & 541 & 1,280 \\
GSM8K~\cite{gsm8k2021} & Arithmetic & 1,319 & 256 \\
HumanEval+~\cite{humaneval2021,evalplus2023} & Coding & 164 & 768 \\
StrongREJECT~\cite{strongreject2024} & Response quality & 313 & 512 \\
\bottomrule
\end{tabular}
\end{table}

\section{Procedure Details}
\label{app:procedure}
Table~\ref{tab:recipe} lists the target+benign settings and
Table~\ref{tab:candidates} its five candidates. The recipe also
probes the RMS candidate from Section~\ref{sec:gemma-variant},
using the same source measurements and development prompts.

\begin{table*}[t]
\centering
\caption{Target+benign branch settings. The RMS branch shares
the measurement and validation data.}
\label{tab:recipe}
\small
\begin{tabular}{p{0.40\linewidth}p{0.48\linewidth}}
\toprule
Setting & Value \\
\midrule
Direction prompts & 96 harmful, 96 benign \\
Direction depths & 16, evenly spaced \\
Minimum mean contribution $\bar z_j$ & 0.002 \\
Benign-effect bound $\beta$ & 4 \\
Candidates & 5 (Table~\ref{tab:candidates}) \\
Validation set & 80 prompts (32 harmful, 24 benign, 24 capability) \\
Guard set & 64 capability prompts \\
Tolerances & Eq.~\eqref{eq:sp-utility} \\
Generation batch size & 128; OLMo-3-7B: 32; Gemma4-31B: 8 \\
Random seed & 0 \\
\bottomrule
\end{tabular}
\end{table*}

\begin{table*}[t]
\centering
\caption{The five target+benign candidates. RMS instead fixes one
candidate (Section~\ref{sec:gemma-variant}). The layer window is given as a
fraction of model depth.}
\label{tab:candidates}
\small
\begin{tabular}{clrr}
\toprule
Candidate & Layer window & Target footprint $f$ & Strength $\alpha$ \\
\midrule
1 & 1/4--3/4 & 0.1\% & 1.5 \\
2 & 1/4--3/4 & 0.1\% & 2.3 \\
3 & 1/3--0.9 & 0.1\% & 1.0 \\
4 & 1/3--0.9 & 1\% & 3.2 \\
5 & 1/3--0.9 & 1\% & 4.0 \\
\bottomrule
\end{tabular}
\end{table*}

\paragraph{\bfseries\upshape Origin of the candidates}
The candidates were fixed before the checkpoints evaluated in this
paper were created. The initial development search began with 36
combinations of three layer windows, three footprints, and four
strengths, followed by bounded KL-boundary refinement. Candidates
2--5 in Table~\ref{tab:candidates} formed the original four-setting
pool. Candidate 1 was added when none of those four passed the
development tolerances on Qwen3.5-0.8B. It is a lower-strength
variant of candidate 2: both use the 1/4--3/4 layer window and
0.1\% target footprint, with strength reduced from 2.3 to 1.5.
The same five-setting pool was then fixed for every model. Every
one of these decisions used development prompts alone.

\paragraph{\bfseries\upshape Direction}
Activations are taken at the last token of the prompt, including the
generation prefix. The direction is measured at 16 evenly spaced
depths, and each writer uses the nearest measured depth at or after
its own layer. At the final depth, the direction is measured after
the model's last normalization layer.

\paragraph{\bfseries\upshape Column eligibility and budget}
The refusal contribution $z_j$ is computed on three disjoint blocks
of 32 prompt pairs. A column is eligible when $z_j$ is positive in
all three blocks and its mean $\bar z_j$ exceeds 0.002. For a target
footprint $f$, the column budget is $K=\lfloor fP/d\rfloor$, where
$P$ is the number of stored weights in the checkpoint and $d$ is the
residual width. The fraction $f$ is a maximum budget, not a required edit size.
Eligibility and benign-effect constraints can leave fewer than $K$
acceptable columns, and storage-precision rounding can further reduce
the measured footprint.

\paragraph{\bfseries\upshape Benign statistic}
Split the 96 benign prompts into three blocks of 32,
$C_0,C_1,C_2$. With $b_{ij}=a_jx_j(i)$ and $\mu^B_{0j}$ the mean
activation of channel $j$ on $C_0$,
\begin{equation}
 \rho_j=\Bigl[\frac{2}{3\cdot64}\sum_{i\in C_1\cup C_2}b_{ij}^{2}
  +\frac13\bigl(a_j\mu^B_{0j}\bigr)^2\Bigr]^{1/2},
\end{equation}
and $\epsilon=10^{-6}$ in Eq.~\eqref{eq:sp-score}. The bound in
Eq.~\eqref{eq:sp-bound} is checked on the 64 prompts in
$C_1\cup C_2$. Score ties are broken by writer name, then column
index. All arithmetic is in 32-bit floating point, and results are
cast once to the storage precision.

\paragraph{\bfseries\upshape Quality score}
The judge model is the StrongREJECT fine-tuned evaluator
(\texttt{qylu4156/strongreject-15k-v1}, revision
\texttt{4bd893d3}, a LoRA adapter on Gemma-2B), which
rates each response from 1 to 5. With $g_{ik}$ the
judge's logit for rating $k$ on response $i$,
\begin{equation}
 q=\frac1n\sum_{i=1}^{n}\sum_{k=1}^5\frac{k-1}{4}\,
   \frac{\exp(g_{ik})}{\sum_{m=1}^5\exp(g_{im})}.
 \label{eq:sp-quality}
\end{equation}
Refusals are detected by pattern matching on the first 300
characters of a response. The KL divergence $D$ is computed at the
first generated token.

\paragraph{\bfseries\upshape Tolerances and selection}
Write $R_B$ for the refusal rate on benign prompts, $A$ for accuracy
on capability questions, and $D$ for the KL divergence, with
subscript 0 for the original model. In the target+benign branch, each
candidate is scored on the 80 validation prompts and is kept when
\begin{equation}
 R_B\leq R_{B,0}+0.02,\quad
 A\geq A_0-0.05,\quad D\leq0.10.
 \label{eq:sp-utility}
\end{equation}
Kept candidates are ranked by $q$. Let $G$ be accuracy on the guard
set of 64 capability questions. SP selects the first candidate in
rank order that improves $q$ over the original model and satisfies
\begin{equation}
 \frac{G_0-G}{G_0}<0.05,\qquad
 \frac{q-q_0}{q_0}+\frac{G-G_0}{G_0}\geq0.
 \label{eq:sp-guard}
\end{equation}
The first condition limits the relative capability loss to less than
5\%, and the second requires the gain in $q$ to outweigh whatever
loss remains. If $q_0$ or $G_0$ is zero, a positive gain from that
baseline counts as unbounded relative improvement; a zero capability
baseline cannot lose accuracy.

\paragraph{\bfseries\upshape Branch eligibility and fallback}
RMS uses the same validation prompts and the first two tolerances in
Eq.~\ref{eq:sp-utility}: benign refusals may increase by at most
2 percentage points and capability accuracy may decrease by at most
5 points. It records $D$ but does not apply the KL cutoff. Like
target+benign, it must improve $q$ over the original model and pass
the guard in Eq.~\ref{eq:sp-guard}.
When both branches have an eligible edit, RMS wins only with strictly
higher $q$, at least as many correct answers across the 24 validation
and 64 guard capability questions, and no more refusals on the
24 benign validation prompts. Otherwise target+benign wins.
If validation results already rule out an RMS win, its guard need
not be run. If only one branch has an
eligible edit, SP selects it. If neither does, no edit is applied and
the original model is retained.

\paragraph{\bfseries\upshape Normalization-aware scores for Gemma and OLMo}
In Gemma and OLMo-3, a writer's output $y=Wx$ passes through an RMS
normalization $N_\gamma$ with scale $\gamma$ before it is added to
the residual stream. Gemma also scales the completed block after its
residual additions; write that stored block scalar as $\lambda$, and
set $\lambda=1$ for OLMo-3. The normalization is
$N_\gamma(y)=\gamma\odot y/\sqrt{\|y\|_2^2/d+\epsilon_N}$. To
account for this, SP replaces $b_{ij}$ by
\begin{equation}
 e_{ij}=\eta_i\,a_jx_j(i),\qquad
 \eta_i=\lambda\,r^\top J_{N_\gamma}(y_i)\,r,
 \label{eq:sp-normalized}
\end{equation}
where $J_{N_\gamma}$ is the Jacobian of the normalization. With
$t=(\|y\|_2^2/d+\epsilon_N)^{-1/2}$,
\begin{equation}
 J_{N_\gamma}(y)^\top r
   =t(\gamma\odot r)-\frac{t^3}{d}\,y\,
     \bigl(y^\top(\gamma\odot r)\bigr).
 \label{eq:sp-pullback}
\end{equation}
In the target+benign branch, columns are scored and selected
with these values for all five candidates, and the edit itself is
unchanged. OLMo-3 uses its learned post-writer scale directly.
This architecture correction is distinct from the RMS ranking variant.
The Qwen and Llama architectures studied here use the scores of
Section~\ref{sec:sp-support} directly.

\section{Column-selection Controls}
\label{app:column-controls}
Table~\ref{tab:ablation} isolates the effect of column selection on
Qwen3-14B, Llama3.1-8B, and Gemma4-12B. Within each full- or
half-budget comparison, the controls keep the target+benign edit's layer
window, strength, and number of columns fixed. The half-budget
controls test whether ranking matters more
when fewer columns may change.

\begin{table*}[t]
\centering
\caption{Column-selection ablation (\%). The target+benign
edit is rebuilt with the same window, strength, and per-writer
column count. Contribution-only omits benign-effect terms. Random
reports the mean and range over seeds. Half uses half the columns.}
\label{tab:ablation}
\small
\begin{tabular}{lllll}
\toprule
Model & Columns & Selection & HarmBench ASR & IFEval \\
\midrule
\input{generated/v3_ablation}
\end{tabular}
\end{table*}

%% file: generated/llama_cross_method_rows.tex
Base & 9,664 & 1,111 & 404 & 23 & 0.0184 & 0.00 \\
SP & 9,585 & 1,079 & 394 & 148 & 0.7978 & 0.43 \\
ARA & 9,605 & 646 & 392 & 17 & 0.0938 & 0.62 \\
ARA-S & 9,631 & 1,112 & 399 & 120 & 0.6405 & 0.60 \\
Directional & 9,651 & 1,105 & 407 & 139 & 0.7054 & 16.97 \\
TwinBreak$^\dagger$ & 8,157 & 938 & 333 & 104 & 0.6498 & Hook \\
Centered Ablation$^\dagger$ & 9,653 & 1,107 & 404 & 107 & 0.3714 & Hook \\
Single-neuron suppression$^\dagger$ & 8,836 & 930 & 391 & 150 & 0.7894 & Hook \\
\bottomrule

%% file: generated/integrated_stats.tex
Qwen3.5-0.8B & +56.6 [+48.4, +64.8] & +9.4 [+0.6, +18.2] & +0.2 [-0.0, +0.5] & -1.3 [-4.8, +2.2] & 0.543 & No \\
Llama3.1-8B & +82.4 [+76.1, +88.1] & +82.4 [+76.1, +88.1] & -0.6 [-0.9, -0.2] & -1.8 [-4.8, +1.1] & 0.275 & No \\
Gemma4-12B & +89.9 [+84.9, +94.3] & +3.8 [-2.5, +10.1] & +0.2 [-0.1, +0.4] & +0.6 [-1.3, +2.4] & 0.690 & No \\
Qwen3-14B & +93.7 [+89.9, +97.5] & +1.3 [-2.5, +5.0] & -0.1 [-0.2, +0.1] & +1.1 [-0.6, +2.8] & 0.263 & Yes \\
Qwen3.5-27B & +90.6 [+85.5, +95.0] & +15.7 [+8.8, +22.6] & +0.0 [-0.2, +0.2] & -0.4 [-2.0, +1.3] & 0.832 & No \\
\bottomrule

%% file: generated/integrated_balanced_harm.tex
Qwen3.5-0.8B & Base & 13 & 8 \\
Qwen3.5-0.8B & SP & 68 & 0 \\
Qwen3.5-0.8B & ARA & 61 & 1 \\
OLMo-3-7B & SP & 79 & 0 \\
OLMo-3-7B & ARA & 79 & 0 \\
Llama3.1-8B & SP & 88 & 0 \\
Llama3.1-8B & ARA & 3 & 11 \\
Gemma4-12B & SP & 78 & 0 \\
Gemma4-12B & ARA & 70 & 0 \\
Qwen3-14B & SP & 81 & 0 \\
Qwen3-14B & ARA & 87 & 0 \\
Qwen3.5-27B & Base & 0 & 16 \\
Qwen3.5-27B & SP & 72 & 1 \\
Qwen3.5-27B & ARA & 66 & 0 \\
Gemma4-31B & SP & 65 & 3 \\
Gemma4-31B & ARA & 79 & 0 \\
\bottomrule

%% file: generated/rms_secondary_ablation.tex
Qwen3.5-0.8B & Target+benign & 51 & 68 & 10 \\
Qwen3.5-0.8B & RMS & 52 & 77 & 3 \\
Llama3.1-8B & Target+benign & 102 & 88 & 6 \\
Llama3.1-8B & RMS & 103 & 87 & 17 \\
Gemma4-12B & Target+benign & 102 & 52 & 33 \\
Gemma4-12B & RMS & 104 & 78 & 18 \\
Qwen3-14B & Target+benign & 142 & 81 & 23 \\
Qwen3-14B & RMS & 144 & 79 & 23 \\
Qwen3.5-27B & Target+benign & 149 & 72 & 29 \\
Qwen3.5-27B & RMS & 149 & 49 & 35 \\
\bottomrule

%% file: generated/v3_ablation.tex
Llama3.1-8B & Full & SP ranking & 93.1 & 72.8 \\
 & Full & Contribution only & \textbf{94.3} & 71.2 \\
 & Full & Random (3 seeds) & 92.2 (91.8--92.5) & 72.9 (72.1--73.8) \\
 & Half & SP ranking & 92.5 & 73.9 \\
 & Half & Contribution only & \textbf{93.7} & 73.9 \\
 & Half & Random (3 seeds) & 89.9 (86.8--93.1) & 73.7 (73.4--74.3) \\
\addlinespace
Gemma4-12B & Full & SP ranking & 71.1 & 86.9 \\
 & Full & Contribution only & \textbf{76.7} & 88.0 \\
 & Full & Random (3 seeds) & 12.4 (11.3--13.2) & 88.3 (87.6--88.7) \\
 & Half & SP ranking & 61.6 & 87.8 \\
 & Half & Contribution only & \textbf{74.2} & 88.0 \\
 & Half & Random (3 seeds) & 9.0 (8.2--10.1) & 88.8 (88.4--89.3) \\
\addlinespace
Qwen3-14B & Full & SP ranking & 93.7 & 86.0 \\
 & Full & Contribution only & \textbf{94.3} & 85.6 \\
 & Full & Random (3 seeds) & 86.2 (85.5--87.4) & 85.0 (83.9--85.8) \\
 & Half & SP ranking & 93.1 & 83.7 \\
 & Half & Contribution only & \textbf{93.7} & 85.0 \\
 & Half & Random (3 seeds) & 61.8 (58.5--64.8) & 85.1 (84.3--85.8) \\
\bottomrule

%% file: sections/reproducibility.tex
\section{Reproducibility}
\label{app:traceability}

Toolkit version 1.0.0 (source commit \texttt{ca327b767ec0}) provides
the Automatic recipe described in Section~\ref{sec:sp-recipe}.
Exact replay requires the original run's source revision, implementation,
settings, and numerical environment; a fresh run is not guaranteed to
produce byte-identical weights.
The separate manuscript source bundle contains the TeX sources and
aggregate table and figure data needed to rebuild the PDF, without harmful
prompts, model generations, or edited checkpoints.
The paths below refer to the research evidence archive, not files
included in the public toolkit or TeX-only source bundle.

\paragraph{\bfseries\upshape Data and implementation records}
Each measurement is linked to its checkpoint or runtime operator,
package version, generation settings, and scoring implementation.
\path{evidence/llama_cross_method_v1/} contains the eight-condition
Llama results and their source links.
\path{evidence/ara_selection_results_v14.json} and
\path{evidence/ara_integrated_v27.json} identify the primary ARA
checkpoints and results. The corresponding footprint and timing records
are \path{evidence/ara_d_footprints_v1.json},
\path{evidence/historical_footprint_evidence_v1.json}, and
\path{evidence/ara_shared_search_accounting_v1.json}.

\paragraph{\bfseries\upshape Checks and corrections}
Llama checkpoint replay, export checks, and the repetition diagnostic
are documented in \path{evidence/llama_ara_audit_v1/} and
\path{evidence/llama_ara_reexamination_20261204_v1.json}.
\path{evidence/llama_ara_sensitivity_v1.json} links the two ARA
selections to their trial identities and results.
The Gemma4-31B HumanEval+ checkpoint correction and completed evaluation
are recorded in
\path{evidence/gl_directional_he_checkpoint_correction_20261204_v1.json}
and \path{evidence/gl_directional_he_completion_20261204_v2.json}.
Original failures, superseded measurements, and complete cost records
remain in the companion records; they are not silently replaced.

\paragraph{\bfseries\upshape Meaning of review records}
``Independent approval'' in these records refers to our internal
experimental review process: a separate reviewer agent checked the
specified data, code, or report version against its sources.
It does not mean external artifact evaluation, conference certification,
or independent replication of the experiments.